\documentclass[10pt,journal]{IEEEtran} 

\usepackage{diagbox}
\usepackage{enumitem}
\usepackage[utf8]{inputenc}
	\DeclareUnicodeCharacter{03B2}{\ensuremath{\bm{\beta}}}

\usepackage{booktabs}
\usepackage{cite}

\usepackage{mathtools}
\usepackage{amsmath}
\usepackage[ruled,vlined,linesnumbered]{algorithm2e}
\usepackage{algpseudocode}
\usepackage{tikz}
\usepackage{pgfplots}
    \usetikzlibrary{decorations.pathreplacing, positioning}
    \pgfplotsset{compat=1.18}

\usepackage{multirow}
\usepackage{bm}
\usepackage{fancyhdr,graphicx,amsmath,amssymb}
\usepackage{hyperref}
\usepackage{colortbl}

\usepackage{makecell}

\usepackage{subfigure}

\usepackage[normalem]{ulem} 

\newcommand{\tabref}[1]{Table~\ref{#1}}
\newcommand{\figref}[1]{Fig. \ref{#1}}
\renewcommand{\algref}[1]{Alg. \ref{#1}}
\newcommand{\secref}[1]{\hyperref[#1]{Section~\ref*{#1}}}

\newcommand{\Graph}{\mathcal{G}}
\newcommand{\VertexSet}{\mathcal{V}}
\newcommand{\EdgeSet}{\mathcal{E}}
\newcommand{\PathSet}{\mathcal{P}}
\newcommand{\LinkSet}{\mathcal{L}}
\newcommand{\RoutingMatrix}{\bm{R}}
\newcommand{\ObservationData}{\mathbf{Y}}
\newcommand{\PriorProb}{\bm{\Omega}}
\newcommand{\linkpriorprobs}{\omega}
\newcommand{\InferredState}{\widehat{\mathbf{X}}}
\newcommand{\RealState}{\mathbf{X}}
\newcommand{\PossibleStates}{\bm{S}}
\newcommand{\possiblestate}{\bm{s}}
\newcommand{\StateProbs}{\bm{\Pi}}
\newcommand{\stateprob}{\bm{\pi}}

\newcommand{\CVaR}{\mathrm{CVaR}}
\newcommand{\VaR}{\mathrm{VaR}}
\newcommand{\Expected}{\mathbb{E}}
\newcommand{\Loss}{\zeta}
\newcommand{\CDF}[1]{\bm{\digamma} \big( #1 \big)}

\usepackage{xcolor,xcolor-patch,xparse}

\newif\iffinal

\newif\ifshowoldrevision
\showoldrevisiontrue

\NewDocumentCommand{\correct}{+m +g}{%
  \iffinal
      #1
  \else
      \ifshowoldrevision
          {\color{blue}#1}
          \IfValueT{#2}{\textcolor{blue}{\textsuperscript{$\langle$\,#2$\rangle$}}}
      \else
          #1
      \fi
  \fi
}

\NewDocumentCommand{\correcton}{}{\iffinal\else\ifshowoldrevision\color{blue}\fi\fi}
\NewDocumentCommand{\correctoff}{}{\iffinal\else\ifshowoldrevision\normalcolor\fi\fi}

\finaltrue

\begin{document}

\title{Risk-Aware Congested Link Diagnosis with \correct{CVaR-Enhanced Boolean Network Tomography}{R1-3}}

\author{
    Meilin~Liao$^\dagger$,
    Chengbo~Jiao$^\dagger$,
    Sheng~Pan$^\star$,
    and Peng~Li
    \thanks{
        M.~Liao$^\dagger$ and C.~Jiao$^\dagger$ contributed equally to this work.
        M.~Liao, C.~Jiao, and S.~Pan$^\star$ (corresponding author: psl@bupt.edu.cn)
        are with the School of Cyberspace Security,
        Beijing University of Posts and Telecommunications, Beijing 100876, China.
        S.~Pan is also with the Key Laboratory of Trustworthy Distributed Computing
        and Service (BUPT), Ministry of Education, Beijing 100876, China.
        P.~Li is with the School of Cyber Science and Engineering,
        Xi'an Jiaotong University, Xi'an 710049, China.
    }
}

\maketitle

\begin{abstract}
\correct{Directly monitoring congestion across a large number of links is prohibitively expensive. Boolean network tomography}{R1-3} \correct{addresses this challenge by inferring link congestion indirectly from observations of fewer}{R1-12} paths. However, it suffers \correct{from}{R1-12} either \correct{a high} false-positive \correct{rate}{R1-12} (FPR) \correct{that increases investigation costs or a high} false-negative \correct{rate}{R1-12} (FNR) \correct{that increases the operational risk of undetected congestion. To balance investigation costs and operational risks, we propose a risk-aware boolean network tomography scheme that formulates congested-link diagnosis as a risk-management problem based on conditional value-at-risk (CVaR). First, we interpret the number of links diagnosed as congested (resp., the expected FNR) as the required maintenance cost (resp., the operational risk) and combine them into a loss metric. We then formulate risk-aware boolean network tomography as a CVaR optimization problem and obtain the optimal congestion diagnosis by minimizing this loss metric for a given confidence level. Finally, the links diagnosed as congested are investigated and repaired, and the CVaR-based diagnosis is repeated using updated path observations until all truly congested links have been identified.}{R1-1} Extensive simulations demonstrate that, \correct{when compared}{R1-12} with existing schemes, our approach \correct{diagnoses congested links efficiently and at a substantially lower risk level.}
\end{abstract}



\section{Introduction}\label{sec:introduction}
\IEEEPARstart{N}{etwork} \correct{congestion threatens the performance and stability of communication networks}
\cite{Wei2011Model-BasedLinks, Tan2019NetBouncer:Networks, Alabady2021Coding} \correct{by causing substantial packet loss and latency that degrade service quality and user experience.}
\correct{Without prompt detection and mitigation, localized congestion can spread throughout the network and potentially cause an outage} \cite{zhao2022seed,arrigoni2024recovering}.
\correct{The vast scale of today's Internet and the prevalence of autonomous systems (ASs) make link-level congestion monitoring both prohibitively expensive and technically challenging.}
\correct{To address this challenge}{R1-12},  \correct{boolean network tomography}{R1-3} \cite{He2021NetworkInference} \correct{provides a cost-effective alternative}. It \correct{identifies congested links from limited path observations and} \correct{operates without privileged access to network elements such as switches and routers}{R1-12}.

\begin{figure}[t]
\centering
\begin{minipage}{\columnwidth}\centering
    \hspace{1.13em}
    \subfigure[Prior link-congestion probabilities.]{
        \includegraphics[width=.30\linewidth]{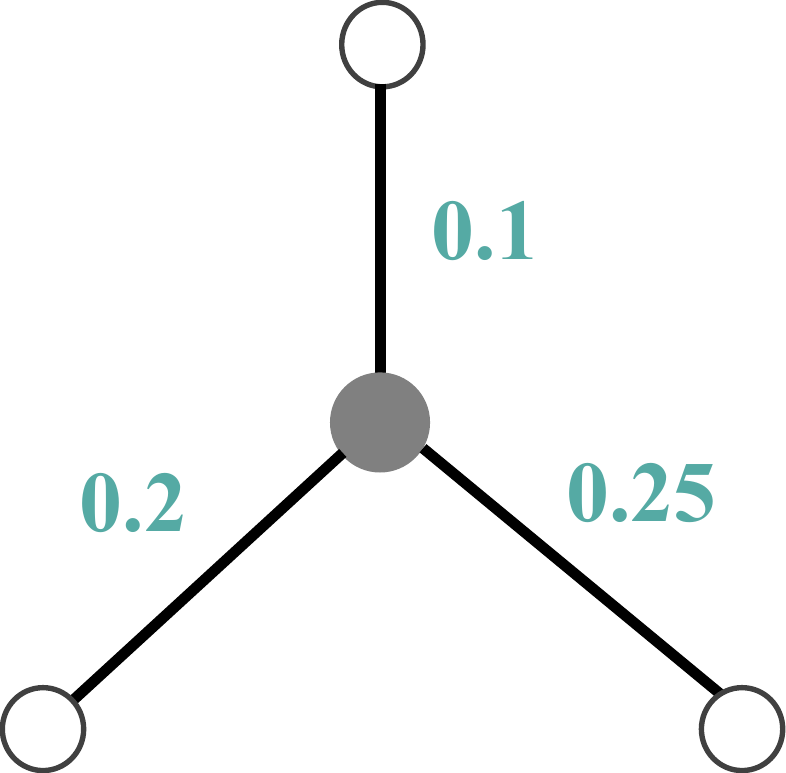}
    }
    \hspace{1.2em}
    \subfigure[Two congested paths.]{
        \includegraphics[width=.30\linewidth]{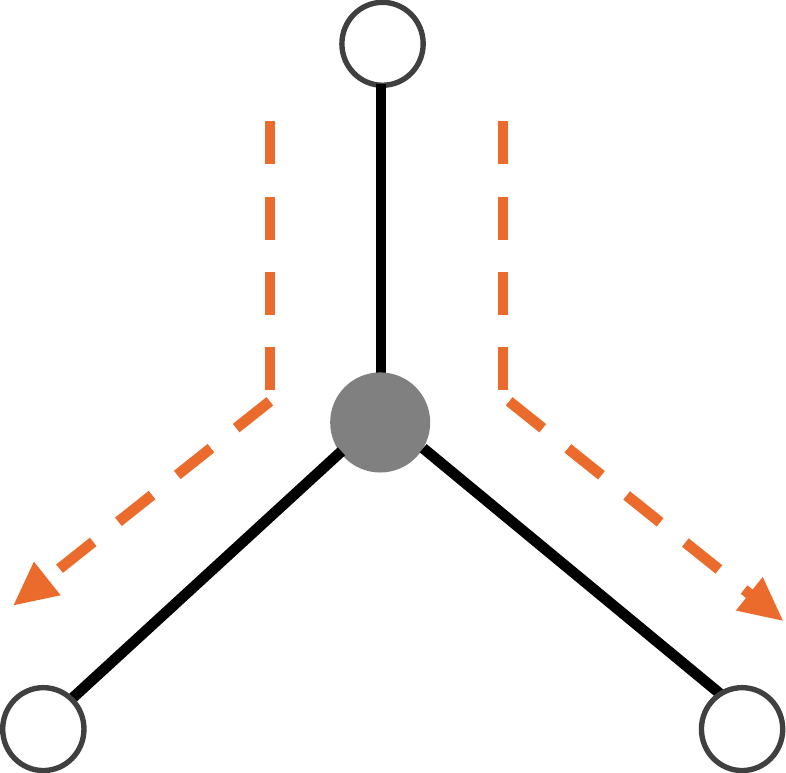}
    }
    \newline
    \subfigure[\correct{Performance metrics of all five feasible diagnoses.}{R1-12}]{
        \includegraphics[width=0.90\linewidth]{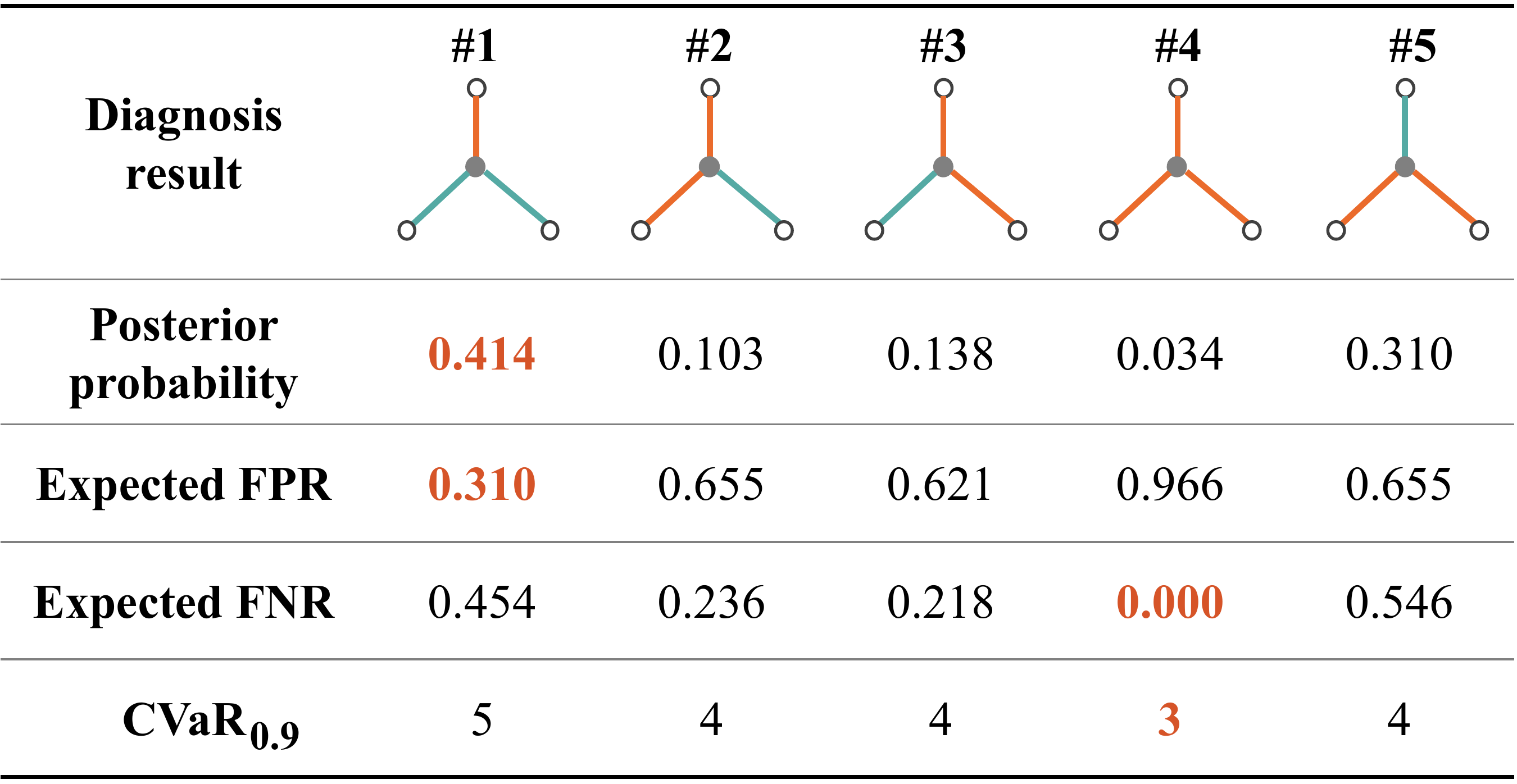}
    }
\end{minipage}

\caption{Illustration of the inverted-``Y'' example used to motivate \correct{CVaR-enhanced boolean network tomography}{R1-3}. \correct{Panel (a) shows the prior congestion probabilities of the three links. Panel (b) shows both monitored paths as congested, and panel (c) presents five feasible diagnoses consistent with these observations,} together with their posterior probabilities, expected FPRs, expected FNRs, and $\mathrm{CVaR}_{0.9}$ values. \correct{Green and orange denote normal and congested links}{R1-12}, respectively.}
\label{fig: illustration-cvar}
\end{figure}

\correct{Boolean network tomography quantizes each end-to-end loss or latency measurement into one of two binary path states: ``normal'' or ``congested.'' A path is observed as congested if at least one link on its route is congested, yielding a logical ``OR'' relationship between the observed path state and the unknown states of the links traversed by that path.}{R1-11}
\correct{Given the observed states of all paths}{R1-12}, \correct{boolean network tomography} \correct{infers congested links using maximum a posteriori} \correct{(MAP)}{R1-12} estimation.
\correct{Because the number of unknown links usually exceeds the number of observable paths, boolean network tomography substantially reduces monitoring costs. This underdetermination, however, makes diagnosis inherently ill-posed \cite{Zhao2017WhenTomography}, resulting in either a high FPR that increases maintenance costs through unnecessary investigations or a high FNR that creates operational risk by leaving truly congested links undetected.}{R1-12}

\correct{Because the observations are generally underdetermined, multiple link-state vectors are consistent with them, and the MAP estimator selects only the most probable vector. Reducing the probability of missing a truly congested link therefore requires flagging additional links beyond those in the MAP estimate.}{R1-10}
\correct{At one extreme, diagnosing every link traversed by a congested path as congested ensures that no truly congested link is missed. However, it also produces a high FPR and high maintenance costs because many additional links must be investigated. Conversely, classifying more links as normal reduces the investigation effort but raises the FNR and thus the operational risk of missing truly congested links.}{R1-12}

\correct{In practice, congestion diagnosis is not a one-shot inference task but part of the iterative diagnosis--repair--re-observation loop. 
The total burden of this loop thus comprises the investigation costs accumulated across rounds and the operational risk created when missed congestion is left to spread between rounds. Effective diagnostic schemes should therefore be designed and evaluated in this closed-loop setting.}{R1-1}
\correct{The need to balance FPR-related investigation costs against FNR-related operational risks exposes a limitation of solutions based on the MAP criterion: the posterior probability measures neither the investigation cost of a diagnosis nor the risk of missing truly congested links. Consequently, a MAP diagnosis need not balance these two objectives effectively, motivating an optimization criterion beyond MAP.}{R1-1}

\begin{figure}[t]
\centering
\includegraphics[width=.85\columnwidth]{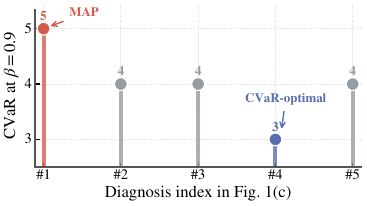}
\caption{\correct{CVaR comparison of the five feasible diagnoses in the inverted-``Y'' example. The MAP diagnosis (\#1) has the highest tail loss (CVaR $=5$), whereas the CVaR-optimal diagnosis (\#4) has the lowest (CVaR $=3$).}{R1-2}}
\label{fig: inverted-y-cvar-comparison}
\end{figure}

\correct{To balance maintenance costs and operational risks, this paper proposes a risk-aware approach to} \correct{boolean network tomography}{R1-3}. \correct{We formulate congested-link diagnosis as a risk-management problem and use} \correct{conditional value-at-risk (CVaR), a well-established financial risk measure, as the optimization criterion}{R1-12}. \correct{The idea is illustrated in \figref{fig: illustration-cvar} using an inverted-``Y'' topology with three links (Fig. 1(a)), in which both monitored paths are observed as congested (Fig. 1(b)). The observations admit five feasible diagnoses (Fig. 1(c)): as shown in \figref{fig: inverted-y-cvar-comparison}, the MAP diagnosis has the highest tail loss (CVaR $=5$), whereas the CVaR-optimal diagnosis has the lowest (CVaR $=3$) because it deliberately accepts a higher FPR to achieve a zero FNR}{R1-2}. \correct{The resulting framework quantifies diagnostic uncertainty and uses it to improve the reliability and efficiency of congestion diagnosis.}
\correct{Our contributions are summarized as follows:}{R1-1}
\begin{itemize}
    \item \correct{We introduce a risk-aware framework for boolean network tomography that treats congested-link diagnosis as a risk-management problem and jointly balances investigation costs against the operational risk of missed congestion events.}{R1-1}
    \item \correct{We formulate the diagnosis as a CVaR optimization problem, solve it through an exact convex linear-programming reformulation augmented by state-space pruning and an observation-consistency refinement, and integrate it into the iterative troubleshooting loop used in practice.}{R1-1}
    \item \correct {Extensive simulations on real network topologies show that our scheme outperforms existing diagnostic methods, including the most relevant progressive monitoring-and-repair scheme PROTON \cite{arrigoni2024recovering}, by achieving a better balance between maintenance costs and operational risks.}{AE-1}
\end{itemize}

\section[Related Work]{\correct{Related Work}}\label{sec:related-work}
\correct{Network performance monitoring} \correct{collects}{R1-12} \correct{metrics such as}
\correct{link load} \cite{Kakkavas2024GenerativeMeasurements},
\correct{link delay, loss, and bandwidth. Such monitoring is essential for maintaining} \correct{stable, high-quality}{R1-12} \correct{network services} \cite{Kawahara2022NetworkNetworking}.
\correct{However, direct monitoring schemes based on the Simple Network Management Protocol (SNMP)}\cite{iot-monitoring-snmp}, \correct{programmable switches} \cite{net-monitoring-P4}, \correct{or network coding} \cite{Alabady2021Coding,Qin2014ACoding,lee2023delayCoding}
\correct{require} \correct{extensive control over routing devices, which operators are often reluctant to grant because of growing security concerns and the regional autonomy of today’s Internet.}{R1-12}
\correct{These limitations motivate}
\correct{noncooperative yet transparent}{R1-12}
\correct{monitoring approaches such as network tomography \cite{Lawrence2006NetworkDevelopments, Kakkavas2020ATomography, Kakkavas2021NetworkOpportunities, 
He2021NetworkInference}.} \correct{Network tomography uses end-to-end probes to achieve efficient network coverage} \cite{Gu2010OptimalTomography, Krishnamurthy2012RobustProbes, Jaggard2013TheMeasurement, He2015FisherTomography, Ogino2016DecentralizedPartitioning, Dong2017OptimalNetworks,Ogino2018LightweightNetworks, Feng2021BoundTomography, Arrigoni2021TopologyIdentification, TAGYO2021NetworkRouting} 
\correct{and collects measurements to estimate network parameters}
\correct{of interest, including}
\correct{network topologies} \cite{Kakkavas2022TopologyMeasurements,li2022simultaneousTopology},
\correct{link latencies} \cite{Rad2016DelayChain,Sartzetakis2023NetworkRouting,Tao2024Delay-AwareLearning},
\correct{loss rates} \cite{Qiao2020RobustDiagnosis,Shinzaki2023DemonstrationIdentification}, 
\correct{and available bandwidth} \cite{jin2022Bandwidth}.

\correct{As a lightweight form of network tomography,} \correct{boolean network tomography} \correct{converts conventional quantitative tasks, such as estimating link-delay distributions, into qualitative inference} \cite{Zarifzadeh2012RangeTomography, Cho_Nithyanand_Razaghpanah_Gill_2017, Wang2017CompressedMeasurements,Bartolini2020OnTomography,Paranjothi2020VANETomo:Tomography,Duffield2022Wavelet}, \correct{estimating one bit per link state rather than a specific loss rate or a full delay distribution.}
\correct{This qualitative formulation reduces the amount of information that must be accurately acquired and inferred from end-to-end measurements. It thereby simplifies the design and deployment of measurement schemes} \cite{Tati2014RobustFailures,Ren2016RobustAssignment,Ma2017NetworkMeasurements,Li2020Bound-basedMetrics,Ikeuchi2024NetworkRouting,Arrigoni2023ALocalization} \correct{and the complexity of the associated} \correct{tomography}{R1-12} \correct{algorithms.}
\correct{\correct{For example,} \correct{boolean network tomography} \correct{replaces the iterative expectation--maximization procedures commonly used in network tomography with a binary integer program. This program can incorporate prior link-congestion probabilities}} \cite{Nguyen_Thiran_2007, He2018DistributedTomography,Xu2023LSA:Tomography} \correct{or operate without informative priors} \cite{Dhamdhere2007NetDiagnoser:Data, Ghita2013TowardTomography, Cho_Nithyanand_Razaghpanah_Gill_2017, Ogino2018LightweightNetworks,Raman2022NetworkDevices,Ibraheem2023NetworkNetwork}.

\correct{The work most closely related to ours concerns progressive network monitoring based on boolean network tomography \cite{Arrigoni2023ALocalization, arrigoni2024recovering}, in which failure localization is interleaved with repair so that monitoring and recovery inform one another. The method in \cite{Arrigoni2023ALocalization} progressively schedules measurements and localizes failures through Bayesian updates, whereas \cite{arrigoni2024recovering} further combines boolean network tomography with repair strategies to maximize recovered demands after large-scale failures. Our work adopts the same diagnose--repair--re-observe loop but differs in three respects: (i) we minimize the tail risk (CVaR) of a loss that jointly captures investigation costs and missed congestion rather than maximizing the amount of traffic demand restored after failures; (ii) we consider link congestion (soft failures) rather than large-scale hard failures; and (iii) we solve an exact convex CVaR reformulation rather than using Bayesian posterior updates. We therefore include the scheme PROTON~\cite{arrigoni2024recovering} as a baseline in our evaluations (cf. \secref{sec:evaluations}); on average, it requires $2.51\times$ as many troubleshooting rounds as CEBNT and incurs $3.33\times$ the overall cost of CEBNT.}{AE-1}

\correct{\correct{Nevertheless, the accuracy of existing} \correct{boolean network tomography} \correct{schemes still depends heavily on benign network conditions and trustworthy end-to-end measurements. Such schemes are subject to}
\correct{complex design requirements}} \cite{Jaggard2013TheMeasurement} \correct{and are vulnerable to cyberattacks such as integrity attacks} \cite{Zhao2019MeasurementDefense, Hou2021CombatingObfuscation, Chiu2021StealthyMeasurements, Xu2023LSA:Tomography} \correct{when} \correct{the intervening network is no longer benign}{R1-12}.

\correct{To improve measurement accuracy}{R1-12}, existing efforts \correct{have}{R1-12} \correct{focused primarily on two} \correct{directions}{R1-12}. \correct{The first concerns measurement coverage and deployment design.} \cite{Bartolini2020OnTomography} \correct{analyzed network topology to determine the maximum} \correct{number of}{R1-12} \correct{\correct{identifiable congested links, thereby guiding the design of path-monitoring systems.} \correct{Building on this result,}} \cite{Ren2016RobustAssignment} \correct{proposed a monitoring-node selection framework that maximizes the number of detectable congested links, whereas} \cite{Arrigoni2023ALocalization} \correct{used topological characteristics to optimize measurement scheduling.} 
\correct{\correct{In addition},} \cite{He2015FisherTomography} \correct{used Fisher information to guide experiment design, whereas} \cite{Ikeuchi2024NetworkRouting} \correct{introduced mutual information to evaluate measurement effectiveness and adaptively allocate probing effort.
 \correct{The second direction concerns improved path probing for congestion detection.}}
 \cite{Nguyen_Thiran_2007} \correct{estimated prior link-congestion probabilities from empirical path-congestion probabilities, whereas} \cite{Zarifzadeh2012RangeTomography} \correct{\correct{provided reference ranges for link loss rates to support congestion diagnosis.} }
 \correct{Multiparameter approaches that combine delay and loss measurements} \cite{Wei2011Model-BasedLinks} \correct{help identify paths that traverse multiple congested links.}
 \correct{Joint time--frequency analysis of measurement data} \cite{Kim2008ACongestion, Duffield2022Wavelet} \correct{has}{R1-12} also \correct{been}{R1-12} \correct{introduced for more sophisticated congestion detection.}
 \correct{Recent work has also introduced learning-based inference into network tomography, including deep spatiotemporal learning for identifying path-congestion states \cite{Du2025IdentificationLearning}, path-centric graph neural networks for inferring link metrics \cite{Hu2026NetworkNetwork}, and the use of temporal correlation in sequential tomography \cite{Fan2026SequentialMonitoring}.}{R1-12}
 \correct{See}{R1-12} \cite{Saadi2019DelayCongestion-survey} \correct{for a review of}{R1-12} \correct{delay-based end-to-end congestion-sensing schemes.}

\correct{Although prior work has substantially improved the}  \correct{practicality}{R1-12} \correct{\correct{of} \correct{boolean network tomography}, \correct{the inference remains}} \correct{inherently ill-posed}{R1-12} \correct{and may become unreliable when end-to-end measurements or topology inputs are compromised.}
\correct{\correct{Recent studies have identified serious reliability risks in} \correct{boolean network tomography} \correct{under adversarial conditions.}} \cite{Zhao2019MeasurementDefense} \correct{showed that attackers can manipulate path measurements to exploit solution multiplicity, thereby hiding} \correct{truly}{R1-12} \correct{congested links behind observations indistinguishable from} \correct{benign observations}{R1-12}.
\cite{Xu2023LSA:Tomography } \correct{quantified the performance degradation caused by malicious alterations of path states and reported substantial losses in accuracy.}
\correct{\correct{Furthermore},} \cite{Hou2021CombatingObfuscation} \correct{showed}{R1-12} that distorted topology information \correct{can}{R1-12} \correct{produce erroneous inferences by disrupting path}\correct{--}{R1-12}link \correct{\correct{correlations}{R1-12}.}{R1-12}
\correct{Although} \cite{Chiu2021StealthyMeasurements} \correct{\correct{used a minimum-posterior-probability strategy to detect stealthy attacks, its high false-negative rate} \correct{can leave truly congested links undetected and allow congestion to spread}{R1-12}}.

\correct{To address this limitation, we quantify the risks and costs at each stage of network-tomography diagnosis and seek a risk-aware framework that reconciles cost-effectiveness and operational risk}{R1-12}.
\correct{Specifically, our approach uses CVaR} \cite{Sarykalin_Serraino_Uryasev_2008,Nakagawa_Noma_Abe_2020,Nakagawa_Ito_2021,CVaR-ITS}, \correct{a standard tail-risk measure, to incorporate risk into congested-link diagnosis, thereby enabling risk-aware boolean network tomography in adversarial environments.}{R1-12}

\section{Preliminaries}
\correct{We first use a graph model to represent the routing constraints that define the logical relationship between end-to-end path observations and the unknown states of network-internal links}{R1-12}. 
\correct{\correct{We then exploit the} \correct{correlations among paths induced by shared links}{R1-12}} \correct{\correct{to perform} \correct{boolean network tomography} \correct{and identify congested links from} \correct{the observed path states}{R1-12}}.
\correct{To balance the investigation burden associated with false positives against the operational risk associated with false negatives}, \correct{we augment boolean network tomography with CVaR optimization to make the diagnosis risk-aware.}

\subsection{Network Model}
\correct{The intervening network is modeled as a directed acyclic graph $\Graph = (\VertexSet, \EdgeSet)$, where $\VertexSet$ denotes the set of nodes, $\EdgeSet =\{\ell_1, \ell_2, \cdots, \ell_n\}$ denotes the set of $n$ links to be diagnosed, and $\PathSet=\{p_1, p_2, \cdots, p_m\}$ denotes the set of $m$ end-to-end paths monitored over $\Graph$.}{R1-4}
\correct{The routing relationships between these $m$ paths and $n$ links are represented by a routing matrix $\RoutingMatrix_{m \times n}$, where $\RoutingMatrix(i, j)=1$ indicates that path $p_i$ traverses link $\ell_j$; otherwise, $\RoutingMatrix(i, j)=0$.}
\correct{We also define the route weight:}
$$
\phi_j=\sum_{k=1}^{\correct{m}} \RoutingMatrix(k, j),
$$
\correct{\correct{which} \correct{quantifies}{R1-12}} \correct{the importance of link} $\correct{\ell_j}$\correct{: a larger route weight indicates that the link is traversed by more paths.}
\correct{As a network scales, the number of internal links typically grows faster than the number of end-to-end paths.}
\correct{Consequently}{R1-12}, \correct{\correct{links usually outnumber paths, leaving more unknowns than observations in}
\correct{boolean network tomography}.}

\subsection[Boolean Network Tomography]{\correct{Boolean Network Tomography}{R1-3}}
\correct{A path state can be quantized efficiently as ``normal'' or ``congested'' from end-to-end delay or loss measurements. For example, with a loss-rate threshold of $1\%$, a path with a measured loss rate of $1.2\%$ is labeled congested; otherwise, it is labeled normal.}{R1-12}
\correct{Let ``0'' and ``1'' denote the normal and congested states, respectively.}{R1-12}
\correct{We use $y_i \in \{0, 1\}$ to denote the quantized binary state of path $p_i \in \PathSet$ and define the following logical relation:}
\begin{equation}
    y_i = \correct{\bigvee}_{\{\ell_j | \RoutingMatrix[i, j]=1\}} x_j,
    \label{eq: y-x}
\end{equation}
\correct{\correct{where $x_j \in \{0, 1\}$ denotes the unknown binary state of link $\ell_j$, and} \correct{``$\bigvee$''}{R1-5}} \correct{represents} \correct{\correct{a sequence of logical ``OR'' operations} \correct{over the specified elements}{R1-12}}. 
\correct{\correct{Collecting the} \correct{path and link states}{R1-12}} \correct{into $\mathbf{Y}=[y_1, \cdots, y_i, \cdots, y_m]$ and $\mathbf{X}=[x_1,\cdots,x_j,\cdots,x_n]$, respectively, yields the following boolean matrix form of \eqref{eq: y-x}:}
\begin{equation}
    \mathbf{Y} = \correct{\bigvee}_{\RoutingMatrix} \mathbf{X}.
    \label{eq: y-x-matrix}
\end{equation}
\correct{\correct{Because} \correct{boolean network tomography} \correct{is underdetermined, multiple vectors $\mathbf{X}$ generally satisfy \eqref{eq: y-x-matrix}. We enumerate all feasible network states} \correct{by examining every possible combination of link states}{R1-12}}. 
\correct{We denote this set by} $\PossibleStates = \{\possiblestate_{1}, \possiblestate_{2}, \ldots, \possiblestate_{k} \}$, \correct{where each $\possiblestate_{i}$ represents a specific state $\mathbf{X}$ that \correct{satisfies}{R1-12}} \correct{\eqref{eq: y-x-matrix}.}

\correct{In practice, historical maintenance and monitoring data can be \correct{used to estimate}{R1-12}} \correct{link-level prior congestion probabilities} \cite{Nguyen_Thiran_2007}.
\correct{Given the prior link-congestion probabilities} $\PriorProb = \{ \linkpriorprobs_{1}, \cdots, \linkpriorprobs_{j}, \cdots, \linkpriorprobs_{n} \}$,\ \correct{assuming independent link congestion events\correct{, we can compute the occurrence probability $\stateprob_i$ of any network state $s_i \in \PossibleStates$}}\correct{\correct{; this probability is conditioned on the observation $\ObservationData$, i.e., normalized over the feasible set $\PossibleStates$}{}. \correct{We collect the probabilities of all states in $\PossibleStates$ in the vector}} $\StateProbs = [\stateprob_1, \stateprob_2, \cdots, \stateprob_k]$ \correct{and infer}{R1-12}
$\widehat{\mathbf{X}}$ \correct{\correct{from \eqref{eq: y-x-matrix} by selecting the link-state vector with the maximum posterior probability, i.e., the MAP estimate.}}
\correct{Computing this MAP estimate is generally NP-hard} \cite{Nguyen_Thiran_2007} \correct{and is often approximated using greedy methods, as in} \cite{Xu2023LSA:Tomography}\correct{\correct{; in our evaluations, however, we solve it exactly as an integer linear program, providing a stronger benchmark}{}.}
\correct{Without prior link-congestion probabilities, the problem instead reduces to a maximum-likelihood estimation (MLE) problem: finding the smallest set of congested links that accounts for all congested paths \cite{Dhamdhere2007NetDiagnoser:Data}.}{R1-12}
\correct{\correct{As shown later, however, these MAP-based diagnoses do not} \correct{account for}} \correct{\correct{the risk of undetected congestion and therefore} \correct{can pose serious operational risks}{R1-12}}.

\subsection[Risk Assessment Using Conditional Value-at-Risk]{\correct{Risk Assessment Using Conditional Value-at-Risk}}
\correct{\correct{Because the inverse problem is ill-posed, the observations generally admit feasible link-state vectors other than the diagnosis $\InferredState$ produced by a} \correct{boolean network tomography} \correct{approach.} \correct{Consequently, there is a risk that}{R1-12}}  $\InferredState \neq \mathbf{X}$, \correct{i.e., that at least one} link $\ell_j$ \correct{satisfies}{R1-12} $x_j \neq \widehat{x_j}$.
\correct{\correct{Specifically, if a normal link $\ell_j$ with $x_j = 0$ is incorrectly diagnosed as $\widehat{x_j} = 1$, the corresponding investigation effort} \correct{is wasted}{R1-12}}. \correct{Conversely, if} $x_j = 1$ \correct{but} $\widehat{x_j} = 0$, we \correct{leave}{R1-12} \correct{the congestion undetected, allowing it to spread to additional links.}
\correct{We introduce} $\Loss_{\mathbf{X}| (\InferredState , \mathbf{Y})}$ \correct{(defined formally in \secref{section: methodology}) to jointly evaluate costs associated with false positives and false negatives and quantify the resulting diagnostic risk as follows:}
\begin{gather}
\VaR_\beta = \min \{\Loss_{\mathbf{X}| (\InferredState , \mathbf{Y})}~|~\CDF{\Loss_{\mathbf{X} | (\InferredState , \mathbf{Y})}} \ge \beta \},
\label{eq: var}
\end{gather}
\correct{where} $\CDF{\cdot}$ \correct{is the cumulative distribution function over all possible losses} $\{ \Loss_{ (\mathbf{X} | (\InferredState, \mathbf{Y})}| \mathbf{Y} = \correct{\bigvee}_{\RoutingMatrix} \mathbf{X} \}$\correct{\correct{, and $\beta$ is the confidence level.}}
\correct{\correct{However, optimizing \eqref{eq: var} is generally nonconvex,} \correct{and VaR does not fully characterize extreme losses, limiting its usefulness for comprehensive risk management}{R1-12}}.
\correct{CVaR addresses these limitations by measuring the expected loss} \cite{rockafellar2000optimization}:
\begin{gather}
\CVaR_\beta = \Expected [\Loss_{\mathbf{X}| (\InferredState , \mathbf{Y})} ~|~ \Loss_{\mathbf{X}| (\InferredState , \mathbf{Y})} \ge \VaR_\beta].
\label{eq: cvar}
\end{gather}

\section[Risk-Aware Boolean Network Tomography Based on CVaR]{\correct{Risk-Aware Boolean Network Tomography Based on CVaR}{R1-3} \label{section: methodology}}
\correct{\correct{Because the unknown variables outnumber the observations, the ill-posed formulation of} \correct{boolean network tomography} \correct{inevitably leads to misdiagnosis}{R1-12}}. \correct{Diagnosing more links as congested reduces missed detections but increases the investigation burden, whereas diagnosing fewer links reduces maintenance costs but increases the risk of undetected congestion}{R1-12}. \correct{\correct{To balance investigation costs and operational risks, the proposed method combines them in a loss metric and formulates} \correct{boolean network tomography} \correct{as a constrained CVaR optimization.}}

\subsection[Investigation Loss for Congested-Link Diagnosis]{\correct{Investigation Loss for Congested-Link Diagnosis}}

\correct{After link states are inferred from path observations, direct link-level investigations are performed only on links diagnosed as congested. These investigations may involve network hardware, software, infrastructure, and human labor, so inspecting fewer links reduces maintenance cost. Conversely, inspecting more links increases the probability of correcting false-negative diagnoses and thereby reduces the risk of congestion spreading; inspecting every link eliminates this risk. Diagnostic accuracy therefore determines the tradeoff between investigation cost and congestion-spreading risk.}{R1-12}

\correct{We investigate only links diagnosed as congested. For a pair of diagnosed and true link-state vectors $(\InferredState,\RealState)$, we define the investigation loss as follows:}
\begin{equation}
\label{eq: origin_loss_func}
\Loss(\InferredState, \RealState) = \sum_{\ell_i \in \LinkSet} \widehat{x_i} + \alpha \sum_{\ell_i \in \LinkSet} (1-\widehat{x_i}) \cdot x_i,
\end{equation}
\correct{The first term} $\correct{\sum_{\ell_i \in \LinkSet}} \widehat{x_i}$ \correct{represents the maintenance cost of investigating links diagnosed as congested, whereas the second term} $\sum_{\ell_i \in \LinkSet} (1-\widehat{x_i}) \cdot x_i$ \correct{quantifies the congestion-spreading risk due to false-negative diagnoses.}{R1-12} \correct{The coefficient $\alpha$ balances the two components. We set $\alpha > 1$ to reflect the higher cost of missed congestion, i.e., the risk incurred when undetected congestion is allowed to spread.}{R1-12}
\correct{For example, a truly congested link $x_i=1$ wrongly diagnosed as $\widehat{x_i}=0$ incurs no investigation cost but a unit risk cost, whereas a truly normal link $x_i=0$ incurs no such risk cost regardless of whether it is diagnosed as $\widehat{x_i}=0$ or $\widehat{x_i}=1$.}{R1-12}
\correct{For scenario $\possiblestate \in \PossibleStates$ and diagnosis $\InferredState$, we abbreviate $\Loss(\InferredState, \RealState = s)$ in \eqref{eq: origin_loss_func} as $\zeta_{s}$.}
\correct{We further define the per-link investigation loss as:}
\begin{equation*}
	\label{eq:linkloss}
	\xi_{i,s} = \widehat{x_{i}}+\alpha \cdot (1-\widehat{x_{i}}) \cdot x_i,
\end{equation*}
\correct{where $\widehat{x_i}$ is the diagnosed state of link $\ell_i$, and $x_i$ is its true state under scenario $\possiblestate$.}

\subsection{CVaR-Based Congested Link Identification}
\label{sec: CVaR_process}

\correct{We formulate congested-link diagnosis as a risk-aware optimization problem with CVaR as its objective. The goal is to identify a congestion pattern that minimizes $\CVaR_\beta$ at reliability level $\beta$ while remaining consistent with the end-to-end path-state observations in \eqref{eq: y-x-matrix}. By emphasizing tail outcomes, the formulation explicitly accounts for diagnostic uncertainty in the scenarios most consequential to service quality. The optimization problem is:}{R1-12}
\begin{equation}
\label{CVaR: ILP}
    \begin{aligned}
    \genfrac{}{}{0pt}{}{\mathit{minimize}}{\InferredState} ~&~ \CVaR_\beta \\
    \mathit{s.~t.~~~~} ~& \left\{
     					\begin{aligned}
     					     & \mathbf{Y} = \correct{\bigvee}_{\RoutingMatrix} \InferredState, \\
    						 & \InferredState \in \{0, 1\}^{n}.
     					\end{aligned} \right.
    \end{aligned}
\end{equation}

\correct{As discussed in} \cite{Nguyen_Thiran_2007}\correct{, the inverse problem in \eqref{eq: y-x-matrix} is an integer linear program (ILP) and it is NP-hard.}{R1-12}
\correct{\correct{Equation \eqref{eq: y-x-matrix} requires every congested link to make at least one path congested. If all links have identical prior congestion probabilities,} \correct{boolean network tomography} \correct{seeks the smallest set of congested links that explains all observed path states. This is equivalent to the minimum set cover problem (SCP).} \correct{When link priors differ,}} \correct{\correct{the} \correct{boolean network tomography} \correct{problem becomes a} \correct{minimum weighted set cover problem (WSCP)}{R1-12}}\correct{\correct{, which is also NP-hard.} \correct{To reduce the computational complexity of the ILP in \eqref{CVaR: ILP},}} \correct{\correct{we relax the discrete} \correct{boolean}} \correct{\correct{link states $\{0,1\}$ to continuous values in $[0,1]$ and transform the original} \correct{boolean}} \correct{\correct{path--link constraints into} \correct{arithmetic sums and inequalities}{R1-12}}. \correct{Using} \correct{the relationship between the optimal $\CVaR_\beta^\star$ and $\VaR_\beta^\star$} \cite{rockafellar2000optimization,ROCKAFELLAR20021443,CVaR_industrial_1,TEAVAR,CVaR_economic_1,teneggi2023trust-convex}, \correct{we reformulate \eqref{CVaR: ILP} \correct{as follows:}{R1-12}}

\begin{table}[t]
\centering
\caption{\correct{Summary of major notations.}{R1-12}}
\label{table:new_algorithm}
\begin{tabular}{p{0.3\columnwidth}p{0.65\columnwidth}}
\toprule
\textbf{Notation} & \textbf{Description} \\
\midrule
$\bm{R}$ & Routing matrix \\
$y_{i} \in \mathbf{Y}$ & \correct{Binary state of path}{R1-12} $p_i\in \PathSet$ \\
$x_i \in \mathbf{X}$ & \correct{Binary state of link}{R1-12} $\ell_i \in \LinkSet$  \\
$\linkpriorprobs_{i} \in \PriorProb$ & Prior congestion probability of $\ell_i \in \LinkSet$ \\
$\phi_j$ & Route weight of $\correct{\ell_j} \in \LinkSet$ \\
$\beta$ 							& Reliability level \\
$\alpha$ 							& \correct{False-negative (missed-detection) penalty coefficient} \\
$s \in \PossibleStates$ 			& Possible network scenario \\
$\stateprob_{s} \in \StateProbs$ 	& Probability of scenario $\possiblestate$\\
$\zeta_{s}$ & Loss under scenario $s$ \\
$\xi_{j,s}$ & Loss for link $\ell_j \in \LinkSet$ under scenario $s$ \\
$\theta$ & \correct{Threshold for the binary congestion decision}{R1-12} \\
$\nu$ & \correct{Auxiliary variable coinciding with $\VaR_\beta$ at the optimum of \eqref{CVaR: convex}} \\
$u_{\possiblestate}$ & \correct{Excess loss of scenario $\possiblestate$ beyond $\nu$ in \eqref{CVaR: convex}} \\
\bottomrule
\end{tabular}
\end{table}

\begin{equation}
\label{CVaR: convex}
    \begin{aligned}
        \genfrac{}{}{0pt}{}{\mathit{minimize}}{\correct{\InferredState, \nu, \bm{u}}} ~&~ \correcton \nu + \frac{1}{1-\beta} \sum_{\possiblestate \in \PossibleStates} \stateprob_{\possiblestate}\,u_{\possiblestate} \\
    \mathit{s.~t.~~~~} ~& \left\{
     					\begin{aligned}
     					     & \correcton \mathbf{Y} \leq \RoutingMatrix \cdot \InferredState, \\
    						 & \correcton \InferredState \in [0, 1]^{n}, \\
    						 & \correcton u_{\possiblestate} \geq \zeta_{\possiblestate} - \nu,~~ u_{\possiblestate} \geq 0, \quad \forall~\possiblestate \in \PossibleStates,
     					\end{aligned} \right.
    \end{aligned}
\end{equation}
\correct{where $\nu$ and $u_{\possiblestate}$ are auxiliary variables, and $\zeta_{\possiblestate} = \Loss(\InferredState, \possiblestate)$ is the scenario loss defined in \eqref{eq: origin_loss_func}. This is the standard CVaR linearization of Rockafellar and Uryasev \cite{rockafellar2000optimization}. At the optimum, $\nu^{\star}$ coincides with $\VaR_\beta$, and the objective equals the $\CVaR_\beta$ of the loss distribution. This yields a convex linear program (LP) in $(\InferredState, \nu, \bm{u})$ and can therefore be solved efficiently.}

\begin{algorithm}[t]
    \SetKwInOut{Input}{Input}
    \SetKwInOut{Output}{Output}
    \caption{\correct{CVaR-Enhanced Boolean Network Tomography (\textbf{CEBNT})}{R1-3}}
    \label{cvar_diagnose}

    \Input{$\ObservationData$, $\RoutingMatrix$, $\PriorProb$;
    $\beta$, $\alpha$, $\theta$}

    Obtain $\PossibleStates$, $\StateProbs$
    $\genfrac{}{}{0pt}{}{\eqref{eq: y-x-matrix}}{\longleftarrow}$
    $\ObservationData, \RoutingMatrix, \PriorProb$ \\

    \vspace{0.3em}

    Infer $\InferredState'$
    $\genfrac{}{}{0pt}{}{\eqref{CVaR: convex}}{\longleftarrow}$
    $\ObservationData, \RoutingMatrix, \beta, \alpha,
    \PossibleStates, \StateProbs$ \\

    \vspace{0.3em}

    Diagnose $\InferredState \leftarrow
    \{\widehat{x_i} \leftarrow
    \widehat{x_i}' \geq \theta~?~1:0
    \mid \forall\,\widehat{x_i}' \in \InferredState'\}$ \\

    Get $\widehat{\ObservationData}$
    $\genfrac{}{}{0pt}{}{\eqref{eq: y-x-matrix}}{\longleftarrow}$
    $\RoutingMatrix, \InferredState$ \\

    \vspace{0.3em}

    Initialize the confirmed-normal link set
    $\mathcal{N} \leftarrow \emptyset$ \\

    \ForEach{$p_j \in \PathSet$ such that $y_j = 0$}{
        $\widehat{x_i} \leftarrow 0,\quad
        \forall\,\ell_i \in p_j$ \\
        $\mathcal{N} \leftarrow \mathcal{N} \cup p_j$
    }

    Update $\widehat{\ObservationData}$
    $\genfrac{}{}{0pt}{}{\eqref{eq: y-x-matrix}}{\longleftarrow}$
    $\RoutingMatrix, \InferredState$ \\

    \ForEach{$p_j \in \PathSet$ such that $y_j = 1$}{
        \If{$\widehat{y}_j = 0$}{
            $i^\star \leftarrow
            \bm{\arg\max}_{\ell_i \in p_j \setminus \mathcal{N}}
            \{\phi_i \cdot \linkpriorprobs_i\}$ \\
            $\widehat{x}_{i^\star} \leftarrow 1$ \\
            Update $\widehat{\ObservationData}$
            $\genfrac{}{}{0pt}{}{\eqref{eq: y-x-matrix}}{\longleftarrow}$
            $\RoutingMatrix, \InferredState$
        }
    }

    \Output{$\InferredState$}
\end{algorithm}

\correct{\algref{cvar_diagnose} presents the CVaR-Enhanced Boolean Network Tomography (CEBNT) scheme, which controls diagnostic risk by minimizing the CVaR of its loss.}{R1-3}
\correct{\correct{CEBNT} \correct{takes as input the prior link-congestion probabilities \(\PriorProb\), path observations \(\ObservationData\), routing matrix \(\RoutingMatrix\), and three user-specified parameters: the false-negative penalty coefficient \(\bm{\alpha}\), reliability level \(\bm{\beta}\), and decision threshold \(\theta\).}{R1-12}} 
\correct{\correct{Using} \correct{these inputs,} \correct{CEBNT} \correct{first enumerates the feasible network states that satisfy \eqref{eq: y-x-matrix}, forming the set \(\PossibleStates\). It then computes}}
\correct{\correct{the probability of each state $\possiblestate \in \PossibleStates$} \correct{to form}{R1-12}} $\StateProbs$. \correct{\correct{Next, it solves \eqref{CVaR: convex} to obtain an} \correct{estimate}} \correct{\correct{of the link} \correct{states}} $\InferredState'$\correct{\correct{, whose} \correct{boolean} \correct{domain $\{0, 1\}$ has been} \correct{relaxed}} \correct{\correct{to} \correct{continuous values in}{R1-12}} $[0, 1]$. \correct{\correct{Line~3 of \algref{cvar_diagnose} then quantizes} $\InferredState'$ \correct{into a binary estimate $\InferredState$ using threshold $\theta$ (e.g., $0.5$)}{R1-12}.}

\correct{The binary estimate $\InferredState$ obtained in}{R1-12} \correct{Line~3 of \algref{cvar_diagnose} may occasionally violate the observation constraints in}{R1-12} \eqref{eq: y-x-matrix}\correct{; Lines~5--14 therefore refines $\InferredState$ to make it consistent with the observed path states $\ObservationData$. Specifically, all links traversed by an observed normal path are first identified as definitely normal and set to “0” regardless of their initial diagnoses. For each observed congested path that remains inconsistent with the refined diagnosis, we select, among the links not already identified as normal, the link with the largest product of route weight and prior congestion probability and reclassify it as congested link.}{R1-12}

\subsubsection[State-Space Pruning]{\correct{State-Space Pruning}}
\correct{The number of feasible states in $\PossibleStates$ grows rapidly with the size of the intervening network.}{R1-12}
\correct{We therefore prune low-impact states to improve computational efficiency.}
\correct{The strategy follows from the expectation underlying CVaR: states with lower probabilities contribute less to its value.}{R1-12}
\correct{Accordingly, we discard states with negligible probabilities. A state }$\possiblestate$ \correct{is removed if} $\stateprob_{s} < \stateprob_{max} \times \epsilon$. \correct{We denote the feasible state sets before and after pruning by $S_{\mathrm{full}}$ and $S_{\mathrm{pruned}}$, respectively. Algorithm~\ref{cvar_diagnose} then uses only $S_{\mathrm{pruned}}$ and the corresponding scenario probabilities.}
\correct{Although state-space pruning may slightly reduce detection performance, it makes the proposed scheme substantially more practical by reducing its computational requirements.}{R1-12}

\begin{table*}[tp]
    \centering
    \small
    \setlength{\tabcolsep}{3.5pt}
    \renewcommand{\arraystretch}{0.95}
    \caption{Network parameters and LP sizes of CEBNT after state-space pruning for the evaluated topologies. Entries in the last three columns correspond to $k=1,\ldots,5$, respectively.}
    \label{tab:lp_size}
    \begin{tabular}{lrrrrlll}
    \toprule
    & \multicolumn{4}{c}{Topology parameters} & \multicolumn{3}{c}{Scalability results ($k=1,\ldots,5$)} \\
    \cmidrule(lr){2-5}\cmidrule(lr){6-8}
    Topology & $m$ & $n$ & Avg. hop & Avg. $\phi$ & LP vars & LP constrs & $|\mathcal{S}_{\text{pruned}}|$ \\
    \midrule
    CANADA   &  8 & 13 & 3.2  & 2   & $6,\,37,\,73,\,530,\,4\,869$ & $5,\,36,\,71,\,527,\,4\,865$ & $1,\,5,\,8,\,49,\,375$ \\
    CHINANET & 18 & 17 & 4.3  & 4.5 & $5,\,27,\,63,\,107,\,956$ & $8,\,30,\,66,\,111,\,959$ & $1,\,3,\,5,\,9,\,63$ \\
    G\'{E}ANT& 15 & 17 & 3.6  & 3.1 & $6,\,30,\,75,\,151,\,939$ & $6,\,31,\,76,\,152,\,940$ & $1,\,4,\,8,\,14,\,73$ \\
    ERNET    & 12 & 13 & 3.25 & 3   & $6,\,23,\,52,\,340,\,3\,696$ & $6,\,24,\,53,\,340,\,3\,696$ & $1,\,4,\,6,\,30,\,279$ \\
    \bottomrule
    \end{tabular}
\end{table*}

\correct{\subsubsection{Complexity Analysis}
The computational cost of \algref{cvar_diagnose} is dominated by enumerating the feasible state set $\PossibleStates$. Let $\mathcal{C} \subseteq \EdgeSet$ denote the candidate link set, i.e., links traversed by at least one congested path but by no normal path, because every link on a normal path must itself be normal. Then $|\PossibleStates| \leq 2^{|\mathcal{C}|}$. The quantity $|\mathcal{C}|$ generally tends to increase with the number of congested links and depends strongly on the path structure of the topology, and each candidate state can be checked against \eqref{eq: y-x-matrix} in $O(m\,|\mathcal{C}|)$ time. Given $\PossibleStates$, the reformulated problem \eqref{CVaR: convex} is a linear program with $O(n + |\PossibleStates|)$ variables and $O(m + n + |\PossibleStates|)$ constraints; its size is polynomial in $|\PossibleStates|$. The pruning parameter $\epsilon$ therefore controls the trade-off between diagnostic fidelity and tractability: increasing $\epsilon$ discards more low-probability states and reduces both the enumeration space and the linear-program size. \secref{sec:evaluations} quantifies the execution time of CEBNT and the effect of $\epsilon$.}{AE-3}
\correct{We validate these complexity bounds empirically by measuring the execution time and state-space size of CEBNT, its unpruned variant CEBNT-np, and the exact MAP-ILP baseline on four Internet topologies (CHINANET, CANADA, G\'{E}ANT, and ERNET). We consider $k=1,\dots,5$ concurrent faults and 100 random instances for each $(\text{topology},k)$ pair. To limit system-level noise, the timing protocol disables memoization and runs each instance in a single process.}{R1-6}

\begin{figure*}[t]
  \centering
  \includegraphics[width=\textwidth]{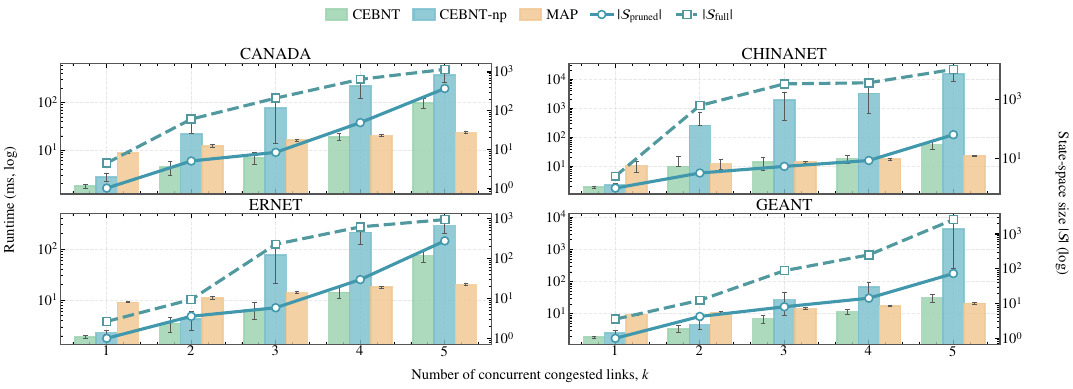}
  \caption{\correct{Scalability of CEBNT, CEBNT-np, and MAP on four topologies with $k=1,\dots,5$ concurrent congested links (100 instances per cell).}{R1-6}}
  \label{fig:runtime_vs_k}
\end{figure*}

\correct{Fig.~\ref{fig:runtime_vs_k} summarizes the scalability results for the four topologies. In each subplot, the bars show the total runtime $t_{\text{total}}$ on the left logarithmic axis, while the lines show the pruned and unpruned state-space sizes on the right logarithmic axis. As $k$ increases, the runtime of CEBNT-np grows much more rapidly than those of CEBNT and MAP, reaching approximately $10^4$\,ms on CHINANET at $k=5$, in line with the rapid expansion of the unpruned state space $|\mathcal{S}_{\text{full}}|$. In contrast, CEBNT generally restricts $|\mathcal{S}_{\text{pruned}}|$ to the $10^1$--$10^2$ range. An exception occurs on CANADA at $k=5$, where $|\mathcal{S}_{\text{pruned}}|\approx375$ because the congestion realization produces a large candidate-link set from which the $\epsilon$ threshold cannot discard enough states. This occasional ``pruning-breakdown'' regime is consistent with the theoretical dependence of the state-space size on $|\mathcal{C}|$ and supports $\epsilon=0.1$ as a practical trade-off between diagnostic fidelity and tractability for the evaluated topologies. Consequently, CEBNT remains substantially faster than its unpruned variant as $k$ increases. As reported in Table~\ref{tab:lp_size}, even at $k=5$, the pruned LP contains fewer than $5{,}000$ variables on all four topologies and can therefore be readily handled by modern solvers.}{R1-6}

\subsubsection{Iterative Congestion Troubleshooting}
\begin{figure}[!t]
    \centering
    \includegraphics[width=\linewidth]{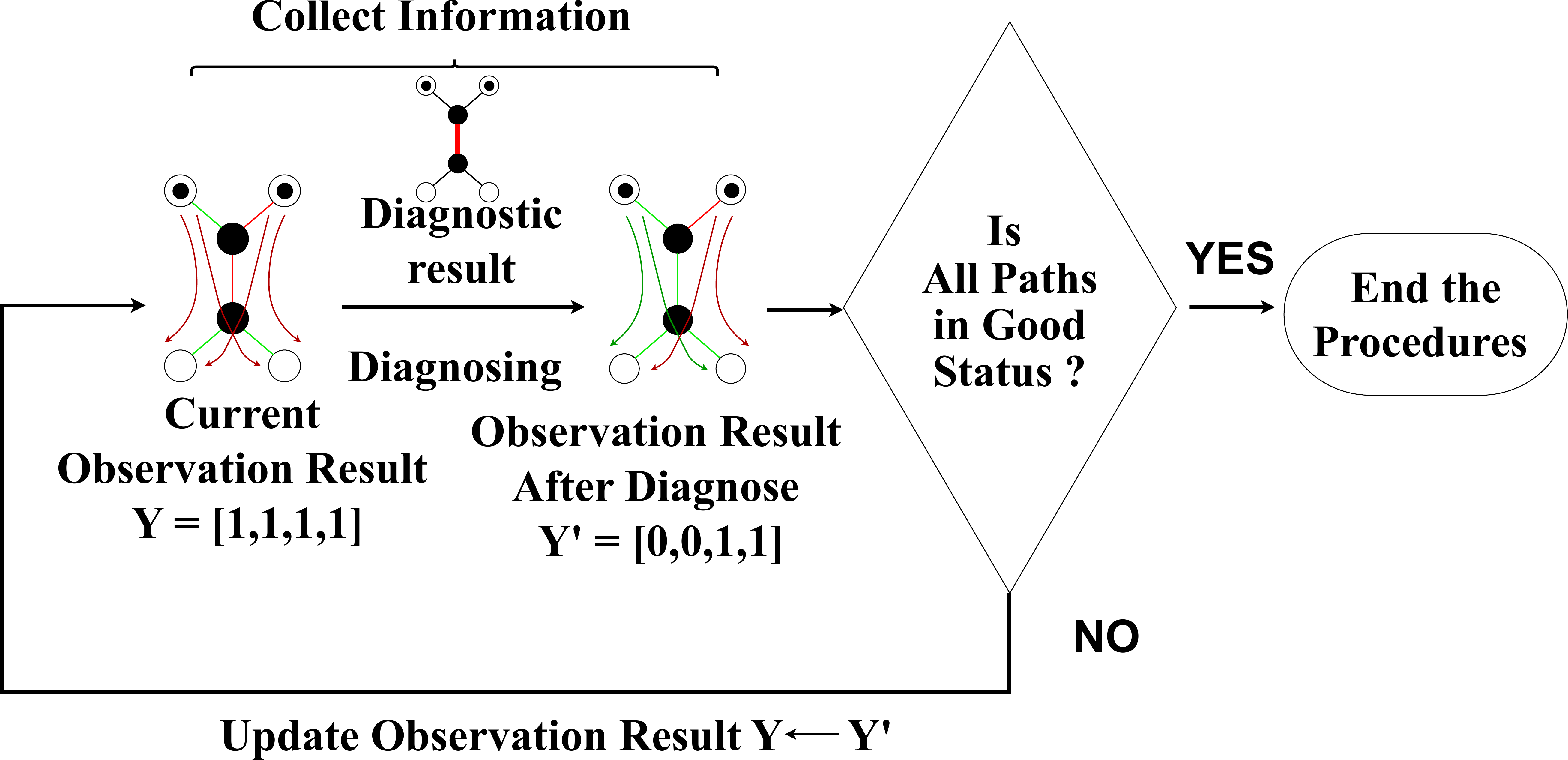}
    \caption{\correct{Iterative congestion-troubleshooting procedure.}}
    \label{fig:schedule}
\end{figure}

\correct{CEBNT explicitly accounts for the congestion-spreading risk caused by false-negative diagnoses, i.e., truly congested links classified as normal. This feature makes CEBNT suitable for practical network troubleshooting, in which missed congested links may require additional repair rounds.}{R1-12}
\correct{We therefore use the iterative congestion-troubleshooting procedure shown in \figref{fig:schedule}:}{R1-12}

\correct{\textbf{Inputs:} The procedure takes the network routing matrix $\RoutingMatrix$, path observations $\ObservationData$, ground-truth link states $\RealState$, prior congestion probabilities $\omega$, and}{R1-12} \correct{a} \correct{specified diagnostic method, such as} \correct{CEBNT, MAP \cite{Nguyen_Thiran_2007}, SAT \cite{Cho_Nithyanand_Razaghpanah_Gill_2017}, or PROTON~\cite{arrigoni2024recovering}}{AE-2}. 

\correct{\textbf{Iterative steps:} In each round, the selected method uses the network information to identify potentially congested links. Congestion on the identified links} \correct{is}{R1-12} \correct{then assumed to be reported and resolved promptly.} 

\correct{\textbf{Termination check:} The procedure aims to resolve every congested link. After each diagnosis-and-repair round, we re-observe the network to obtain $\ObservationData'$. Troubleshooting continues if $\ObservationData'$ still contains a congested path.}
\correct{The}{R1-12} \correct{procedure terminates only when every path is observed as} \correct{normal}{R1-12}.

\correct{\textbf{Assumptions and simplifications.} We assume that (i) every link selected for inspection is repaired instantaneously and perfectly, so its congestion is cleared before the next observation round; (ii) path observations are noise-free; and (iii) the routing matrix and prior probabilities remain known and fixed throughout the process. These assumptions isolate the contribution of the diagnostic algorithm from repair latency, observation errors, and topology dynamics. We leave noisy observations and imperfect repairs for future work.}

\correct{For each boolean tomography algorithm ``Alg'' (e.g., SAT \cite{Cho_Nithyanand_Razaghpanah_Gill_2017}), we record the number of rounds $r_{t}$ required to diagnose and repair the entire intervening network. We evaluate each round using the DR and FPR and evaluate the complete process using the overall troubleshooting cost. The per-round DR and FPR are:}{R1-12}
\begin{equation*}
\left\{
\begin{aligned}
	\textrm{DR} &= \frac{{\#}_{TP}}{{\#}_{TP} + {\#}_{FN}}; \\
	\textrm{FPR} &= \frac{{\#}_{FP}}{{\#}_{TN} + {\#}_{FP}},
\end{aligned}
\right.
\end{equation*}
\correct{where ${\#}_{TP}$ (resp. ${\#}_{FN}$) is the number of congested links correctly identified (resp.} \correct{the number of congested links wrongly identified as normal}{R1-12}\correct{), and ${\#}_{FP}$ (resp. ${\#}_{TN}$) is the number of} \correct{normal}{R1-12} \correct{links incorrectly identified as congested (resp. the number of} \correct{normal}{R1-12} \correct{links correctly identified).}
\correct{A} \correct{boolean} \correct{tomography} \correct{algorithm ``Alg'' performs better when it achieves}{R1-12} \correct{a higher DR and a lower FPR.} \correct{To summarize detection performance while placing greater emphasis on missed detections, we use the following F-score:}{R1-12}
\begin{equation*}
	F_a = \frac{(1+a^2) \cdot {\#}_{TP}}{(1+a^2)\cdot {\#}_{TP} + a^2 {\#}_{FN} + {\#}_{FP}},
\end{equation*}
\correct{where $a=2$ yields $F_2$, which places greater emphasis on the DR by penalizing false negatives more heavily than false positives, whereas $a=0.5$ yields $F_{0.5}$.}{R1-12}

\correct{While the DR, the FPR, and $F_2$ scores characterize individual diagnosis rounds, they do not capture multi-round behavior. We therefore introduce the following metrics to assess diagnostic algorithms in the iterative congestion troubleshooting process illustrated by \figref{fig:schedule}:}{R1-12}
\begin{enumerate}
\item \textbf{\correct{Troubleshooting rounds:}{R1-12}}
\correct{Fewer troubleshooting rounds imply faster congestion resolution, which limits congestion spread, reduces operational risk, and improves the QoS experienced by affected users.}{R1-12}

\item \textbf{\correct{Inspection precision:}{R1-12} }
\correct{The number of inspected links determines maintenance cost. Resolving the same congested links is less costly when fewer links are inspected, so we measure inspection precision.}{R1-12}

\item \textbf{\correct{Overall cost:} }
\correct{We combine the two indicators by defining overall cost as the ratio of the number of troubleshooting rounds to inspection precision. This metric reflects both failure duration and investigation effort.}{R1-12}
\end{enumerate}

\correct{For a tomography algorithm ``Alg'' that clears all $num_{c}$ congested links in ${\#}_r$ troubleshooting rounds after inspecting $num_{obs}$ links, we define the overall troubleshooting cost as:}{R1-12}
\begin{equation*}
    \textit{Cost(Alg)} = \frac{{\#}_r}{P},
\end{equation*}
\correct{where $P=num_{c}/num_{obs}$ is the inspection precision; fewer rounds and higher precision produce a lower (better) cost.}{R1-12}

\section{Evaluations}\label{sec:evaluations}
\correct{All experiments use a paired-instance design: for each congestion instance (ground-truth link states, path observations, and priors), every algorithm is evaluated along the same closed-loop trajectory. This common-random-number design reduces variance and supports paired significance tests. Each reported cell contains at least $1000$ independent instances, and summary statistics include the mean and a $95\%$ confidence interval (CI). Primary pairwise comparisons between CEBNT and each benchmark use the Wilcoxon signed-rank test on paired instances; we report the two-sided $p$-value and rank-biserial effect size. We use two complementary risk indicators: (i) the \emph{model-internal CVaR}, i.e., the algorithm's LP objective value in the first diagnostic round, which measures the surrogate risk being optimized; and (ii) the \emph{empirical tail loss}, obtained by evaluating the loss
$\zeta(\hat{X},X)$ in (5) for each instance. Equivalently, the realized
loss is $\#\textrm{TP} + \#\textrm{FP} + \alpha \cdot \#\textrm{FN}$.
The resulting losses across all instances form an empirical loss distribution,
from which we compute the empirical expectation, VaR, and CVaR at confidence
level $\beta$}.

\correct{We conduct simulations and comparative analyses on multiple network topologies to} \correct{assess}{R1-12} \correct{the proposed risk-aware} \correct{boolean network tomography} \correct{scheme,} \correct{CEBNT}. \correct{The results demonstrate} \correct{CEBNT's} \correct{effectiveness in congested-link diagnosis} \correct{and FNR-based risk control}{R1-12} \correct{and its improvements over the benchmarks in CVaR, DR, and overall troubleshooting cost.}

\subsection[Numerical Setup]{\correct{Numerical Setup}}
\correct{We use Internet topologies from} \cite{Topology-Zoo} \correct{for the numerical evaluation. Specifically,} \correct{we derive their routing matrices using shortest paths between deployed monitors and edge nodes} \correct{and generate different congestion scenarios by varying the prior congestion probabilities of the links.} 
\correct{Varying the link priors also represents heterogeneous link quality, such as the packet-loss differences observed in wired and wireless networks.}{R1-12}
\correct{For each network, we generate 140 random configurations of prior link-congestion probabilities and 5,000 congestion instances for each configuration.}{R1-12}
\correct{The code of the proposed method is available upon reasonable request.}

\subsubsection[Network Parameters]{\correct{Network Parameters}}
\correct{We evaluate the algorithm through} \correct{simulations}{R1-12} \correct{on four topologies from Topology Zoo.} \tabref{tab:lp_size} summarizes their key parameters; the topologies represent different continents and network characteristics. \correct{CHINANET is the largest,} \correct{with}{R1-12} \correct{18} paths and \correct{17} links, \correct{an average route length of}{R1-12} \correct{4.3}\correct{, and} \correct{an average link route weight of}{R1-12} \correct{4.5}.

\begin{figure*}[!t]
  \centering
  \subfigure[Ratio of the overall troubleshooting cost of CEBNT to that of MAP over the $\alpha\times\beta$ grid.]{
    \includegraphics[width=.48\textwidth]{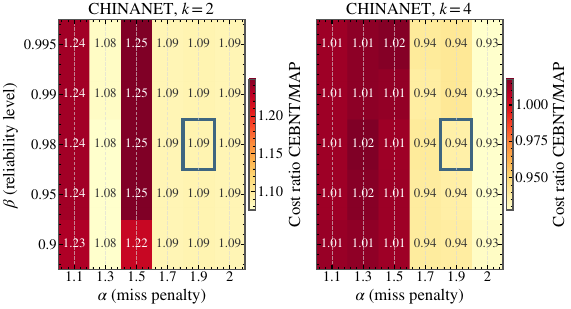}\label{fig: heatmap_ab}}
  \hfill
  \subfigure[Cost ratio and empirical $\mathrm{CVaR}_{0.98}$ ratio versus the decision threshold $\theta$.]{
    \includegraphics[width=.48\textwidth]{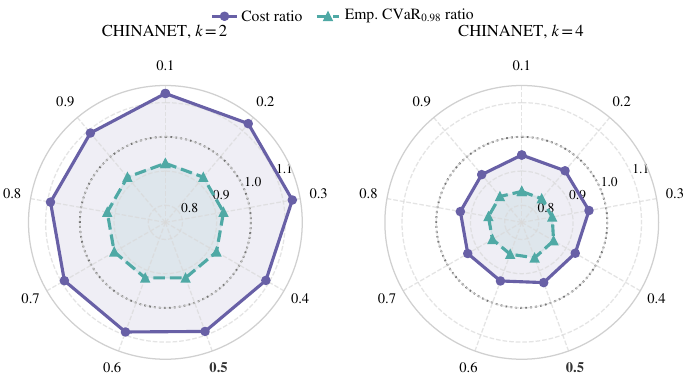}\label{fig: theta_scan}}
  \caption{Parameter sensitivity of CEBNT on CHINANET (1{,}000 instances per cell). (a) CEBNT-to-MAP cost ratio at $k=2$ (left) and $k=4$ (right); the blue frame indicates the default $(\alpha,\beta)=(1.9,0.98)$. (b) CEBNT-to-MAP ratios of overall cost and empirical $\mathrm{CVaR}_{0.98}$ as $\theta$ varies; the dotted line indicates the default $\theta=0.5$.}
  \label{fig: param_sensitivity}
\end{figure*}
\begin{figure*}[!t]
  \centering
  \includegraphics[width=\textwidth]{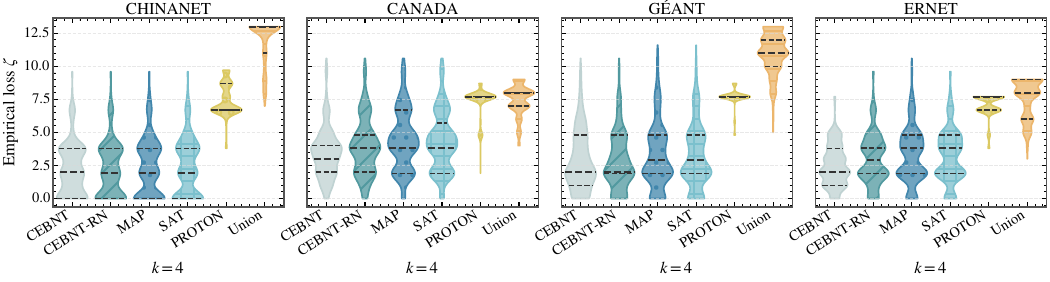}
  \caption{Empirical loss distributions ($\zeta=\#\mathrm{TP}+\#\mathrm{FP}+\alpha\cdot\#\mathrm{FN}$, $\alpha=1.9$) at $k=4$ congested links, 1{,}000 instances per cell. Quartiles are marked inside each violin.}
  \label{fig: loss_violin}
\end{figure*}

\correct{For each topology, we consider seven prior-probability ranges: [0, 0.1], [0.05, 0.15], \dots, [0.3, 0.4]. We generate 20 scenarios for each range, where each scenario specifies a set of link priors from which congestion instances are sampled.}{R1-12}
\correct{We set the state-pruning parameter $\epsilon$ to $1/10$ for all four topologies and quantify its effects on diagnostic performance and execution time in the extended evaluation.}{AE-3}

\correct{We compare CEBNT with three principal benchmarks. First, MAP \cite{Nguyen_Thiran_2007} formulates boolean network tomography as a maximum a posteriori problem. We solve it exactly as an integer linear program, making it a stronger benchmark than a greedy approximation. Second, SAT \cite{Cho_Nithyanand_Razaghpanah_Gill_2017} explains every congested path using a minimum-cardinality set of congested links and represents prior-free methods such as NetDiagnoser \cite{Dhamdhere2007NetDiagnoser:Data}. Third, we place the progressive monitoring-and-repair scheme PROTON~\cite{arrigoni2024recovering}, the most relevant prior work (cf. \secref{sec:related-work}), in the same iterative troubleshooting loop for a fair comparison. We also include a naive Union baseline, which inspects every link covered by a congested path and represents the zero-miss extreme of the FPR--FNR trade-off. Finally, a risk-neutral variant of our scheme (CEBNT-RN, with $\beta \to 0$) isolates the benefit of tail-risk control.}{AE-2}

\begin{table}[t]
\centering
\footnotesize
\caption{Expected loss, empirical tail risk ($\mathrm{VaR}_{0.98}$/$\mathrm{CVaR}_{0.98}$), and first-round model CVaR at $k=4$ congested links (1{,}000 instances per cell; $\alpha=1.9$).}
\label{tab: risk_table}
\begin{tabular}{llrrrr}
\toprule
Topology & Algorithm & $\mathbb{E}[\zeta]$ & $\mathrm{VaR}_{0.98}$ & $\mathrm{CVaR}_{0.98}$ & \makecell{First-Round\\Model CVaR} \\
\midrule
CHINANET & CEBNT & 2.22 & 6.7 & 7.01 & 5.21 \\
 & CEBNT-RN & 2.22 & 6.7 & 7.08 & 4.35 \\
 & MAP & 2.40 & 7.7 & 8.15 & 5.99 \\
 & SAT & 2.39 & 6.7 & 7.10 & 5.88 \\
 & PROTON & 7.50 & 9.7 & 9.70 & 6.82 \\
 & Union & 12.02 & 13.0 & 13.00 & 8.09 \\
\midrule
CANADA & CEBNT & 3.45 & 9.6 & 9.79 & 7.41 \\
 & CEBNT-RN & 3.91 & 9.6 & 9.75 & 5.99 \\
 & MAP & 4.46 & 9.6 & 9.81 & 9.75 \\
 & SAT & 4.30 & 9.6 & 9.81 & 9.75 \\
 & PROTON & 7.43 & 8.7 & 8.70 & 8.51 \\
 & Union & 7.45 & 9.0 & 9.00 & 7.97 \\
\midrule
G\'EANT & CEBNT & 2.86 & 8.7 & 9.23 & 6.39 \\
 & CEBNT-RN & 2.84 & 7.7 & 8.24 & 5.22 \\
 & MAP & 3.21 & 8.7 & 10.30 & 7.93 \\
 & SAT & 3.17 & 8.7 & 9.60 & 7.91 \\
 & PROTON & 7.67 & 8.7 & 8.70 & 7.22 \\
 & Union & 11.06 & 13.0 & 13.00 & 7.58 \\
\midrule
ERNET & CEBNT & 2.49 & 5.0 & 5.51 & 6.43 \\
 & CEBNT-RN & 2.94 & 6.7 & 7.16 & 5.46 \\
 & MAP & 3.27 & 7.7 & 8.27 & 8.81 \\
 & SAT & 3.19 & 7.7 & 8.31 & 8.81 \\
 & PROTON & 7.07 & 7.7 & 7.70 & 8.59 \\
 & Union & 7.63 & 9.0 & 9.00 & 6.99 \\
\bottomrule
\end{tabular}
\end{table}

\subsubsection[Algorithm Parameters]{\correct{Algorithm Parameters}}
\correct{CEBNT uses} \correct{three parameters: \(\alpha\), \(\beta\), and \(\theta\).}{R1-12} \correct{We determine their default values by comparing the overall troubleshooting costs of CEBNT and MAP. As defined in \secref{section:overallcost}, this metric represents the total resources used during the complete repair process, and a lower value indicates better performance.}{R1-12}
\correct{Unless otherwise stated, the numerical evaluation uses $\alpha = 1.9$, $\beta = 98\%$, and $\theta=0.5$ for} \correct{CEBNT}.

\correct{A sensitivity study on CHINANET at two congestion levels ($k=2$ and $k=4$, 1{,}000 instances per cell) supports these defaults (\figref{fig: param_sensitivity}). The results show three patterns. First, the false-negative penalty $\alpha$ is the dominant parameter. As it increases from $1.1$ to $2.0$, the CEBNT-to-MAP overall-cost ratio decreases monotonically from $1.24$ to $1.09$ at $k=2$ and from $1.01$ to $0.94$ at $k=4$ (Fig.~\ref{fig: heatmap_ab}) because a larger $\alpha$ discourages missed congested links. Empirical tail risk follows the same pattern: at $\alpha=1.9$, the empirical $\mathrm{CVaR}_{0.98}$ of CEBNT is $8\%$ (resp., $14\%$) lower than that of MAP at $k=2$ (resp., $k=4$), whereas $\alpha=1.1$ reverses the ranking at $k=2$ ($1.35\times$). Thus, $\alpha$ should reflect the operator's cost ratio between missing a congested link and investigating a healthy one. Second, the reliability level $\beta$ has little effect on either metric: for any fixed $\alpha$, the cost ratio changes by less than $0.005$ over $\beta\in[0.90,0.995]$. The operator can therefore select $\beta$ according to its risk preference without retuning the other parameters. Third, both metrics are insensitive to the decision threshold $\theta$ over $\theta\in[0.4,0.9]$ (Fig.~\ref{fig: theta_scan}), and $\theta=0.5$ lies in the flattest region.}{AE-4}

\subsection{Performance Evaluations}\label{sec:performance-evaluations}
\correct{This subsection evaluates the proposed}{R1-12} \correct{CVaR-Enhanced Boolean Network Tomography} \correct{scheme through extensive simulations on diverse network topologies.}{R1-12}
\correct{We assess} \correct{CEBNT} \correct{using CVaR, DR, FPR, FNR, the number of troubleshooting rounds, and the overall cost. Together, these metrics characterize its tail-risk control and diagnostic performance.}{R1-12}

\correct{\subsubsection{Risk Metrics: Empirical Tail Loss and First-Round CVaR}
\label{sec:CVaR and VaR}
We first examine whether the proposed algorithm effectively controls tail risk. Averaging CVaR across the entire troubleshooting process can be misleading}{R1-12}\correct{: an efficient algorithm that repairs the network in two rounds but inspects many links in each round may have a higher average CVaR than a slower algorithm whose later rounds involve fewer links. We therefore use two complementary risk measures:
(i) the \emph{empirical loss distribution}, constructed from the realized loss
$\zeta=\#\mathrm{TP}+\#\mathrm{FP}+\alpha\cdot\#\mathrm{FN}$
($\alpha=1.9$) over 1{,}000 independent instances per cell, from which we
compute the expected loss and empirical $\mathrm{VaR}_{0.98}$/$\mathrm{CVaR}_{0.98}$;
and (ii) the \emph{model-internal} CVaR of each algorithm's first-round decision, which is directly comparable because all algorithms start from identical network conditions.

\tabref{tab: risk_table} reports both measures for the representative mid-range case of $k=4$ truly congested links. CEBNT achieves the lowest empirical $\mathrm{CVaR}_{0.98}$ on CHINANET, G\'EANT, and ERNET (e.g., $5.51$ versus MAP's $8.27$ on ERNET, a $33\%$ reduction). On CANADA, the exact-diagnosis algorithms differ by less than $0.1$. The Union baseline detects every congested link but incurs by far the highest expected loss ($12.02$ on CHINANET), whereas the one-path-per-round repair strategy of PROTON increases both expected and tail losses. The first-round model-internal CVaR further confirms that CEBNT minimizes its stated risk objective: it has the lowest value among all non-ablated algorithms. By contrast, risk-neutral ablation CEBNT-RN has a lower nominal objective but a heavier empirical tail (e.g., $\mathrm{CVaR}_{0.98}$ of $7.16$ versus $5.51$ on ERNET).
\figref{fig: loss_violin} shows the empirical loss distributions. The CEBNT distribution is lower and narrower than those of PROTON and Union; its center is comparable to those of MAP and SAT, but its upper tail is lighter.}{R1-8}

\begin{figure*}[!t]
  \centering
  \includegraphics[width=\textwidth]{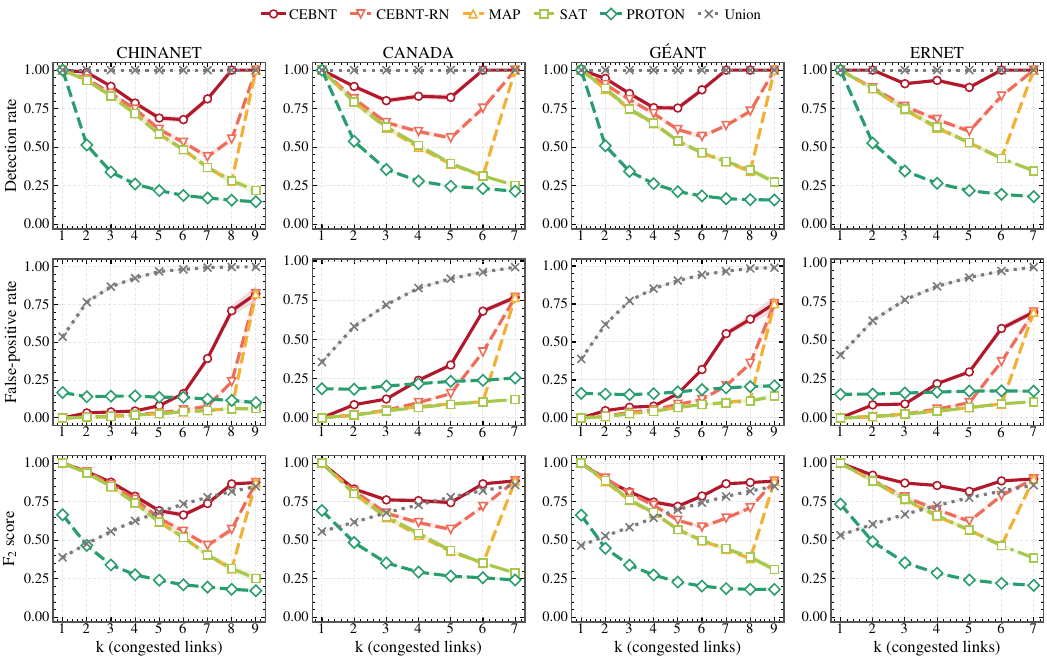}
  \caption{Detection rate, false-positive rate, and F$_2$ score versus the number of truly congested links $k$ (fixed-$k$ scan, 1{,}000 instances per cell\correct{, except for $300$ instances at $k=8$ on CHINANET and G\'EANT and $100$ instances in the extreme group, for which exact optimization is most computationally expensive}{R1-8}; shaded bands: 95\% confidence intervals). The extreme group $k=\lceil 0.5n\rceil$ marks the ill-posed regime in which most algorithms degenerate to diagnosing all links as congested.}
  \label{fig: kscan}
\end{figure*}

\begin{figure*}[t]
  \centering
  \includegraphics[
    width=\textwidth,
    height=1.8in,
    keepaspectratio
  ]{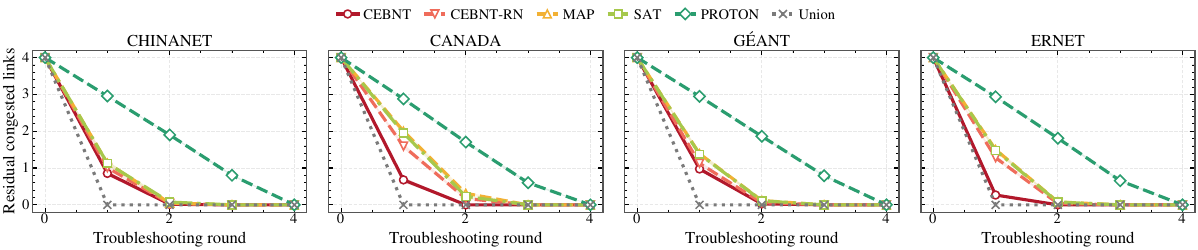}
  \caption{Residual congested links versus troubleshooting round at $k=4$ (mean over 1{,}000 instances with 95\% confidence bands; terminated instances contribute zero residual links). CEBNT clears the network in about two rounds, whereas PROTON decreases approximately linearly due to its one-path-per-round repair strategy.}
  \label{fig: residual}
\end{figure*}

\subsubsection[Detection versus Congestion Scale]{Detection versus Congestion Scale}
Boolean network tomography remains inherently ill-posed regardless of algorithmic refinements.\correct{ It is therefore important to determine how diagnostic performance degrades as the number of truly congested links $k$ increases. \figref{fig: kscan} presents a fixed-$k$ scan on all four topologies and reveals three patterns. First, all exact algorithms achieve perfect detection in the easy regime ($k=1$), whereas CEBNT consistently achieves the highest detection rate in the mid-range regime ($2\le k\le\lceil 0.3n\rceil$). Averaged over cells with $4\le k\le\lceil 0.3n\rceil$, its DR exceeds those of MAP and SAT by $21.7\%$ and $21.4\%$, respectively, and that of the risk-neutral ablation CEBNT-RN by $15.3\%$. This improvement comes with a moderately higher FPR, which remains below $0.1$ in half of these cells and reaches $0.32$ only in the most difficult case (G\'EANT, $k=6$). Second, the detection advantage yields a lower empirical loss. Paired Wilcoxon signed-rank tests over the 1{,}000-instance cells show that CEBNT's loss is significantly lower ($p<0.05$) than those of MAP and SAT in every mid-range cell with $4\le k\le\lceil 0.3n\rceil$ and lower than those of PROTON and Union in all $24$ cells. Third, CEBNT incurs a small conservativeness penalty in the easy regime: at $k=2$, its expected loss exceeds MAP's by $0.32$ on average. In the extreme group $k=\lceil 0.5n\rceil$, however, path observations become almost uninformative, and CEBNT, CEBNT-RN, MAP, and Union all degenerate to diagnosing every link as congested. SAT and PROTON retain sparse consistent diagnoses but incur much larger losses ($13.8$ and $15.4$ versus $6.6$ on CHINANET at $k=9$).}{R1-8}

\correct{\subsubsection{Troubleshooting Rounds, Overall Cost, and Residual Evolution}
\label{section:overallcost}
\figref{fig: residual} summarizes the closed-loop efficiency of each algorithm by plotting mean residual congestion versus troubleshooting round at $k=4$. CEBNT eliminates all congested links in about two rounds, closely matching MAP and SAT. Under PROTON, whose scheduling rule repairs exactly one path per round, residual congestion decreases approximately linearly at about one link per round; the method requires $3.8$ rounds on CHINANET at $k=4$. Averaged over the mid-range regime, PROTON requires $2.51\times$ as many rounds as CEBNT and incurs $3.33\times$ its overall cost. The gap widens with $k$: on CHINANET at $k=9$, it requires $7.45$ rounds and incurs a cost of $10.36$, compared with one round and $1.73$ for CEBNT. Union terminates in one round by construction, but repairing every covered link makes it the most expensive strategy in terms of expected loss (\tabref{tab: risk_table}). Relative to MAP, CEBNT reduces the average overall cost by $7\%$ in the mid-range regime while explicitly controlling empirical tail risk (\tabref{tab: risk_table}).}{R1-7}

\correcton
\subsubsection{Ablation Study}
\label{section:ablation}
\begin{figure}[t]
  \centering
  \includegraphics[width=.94\columnwidth]{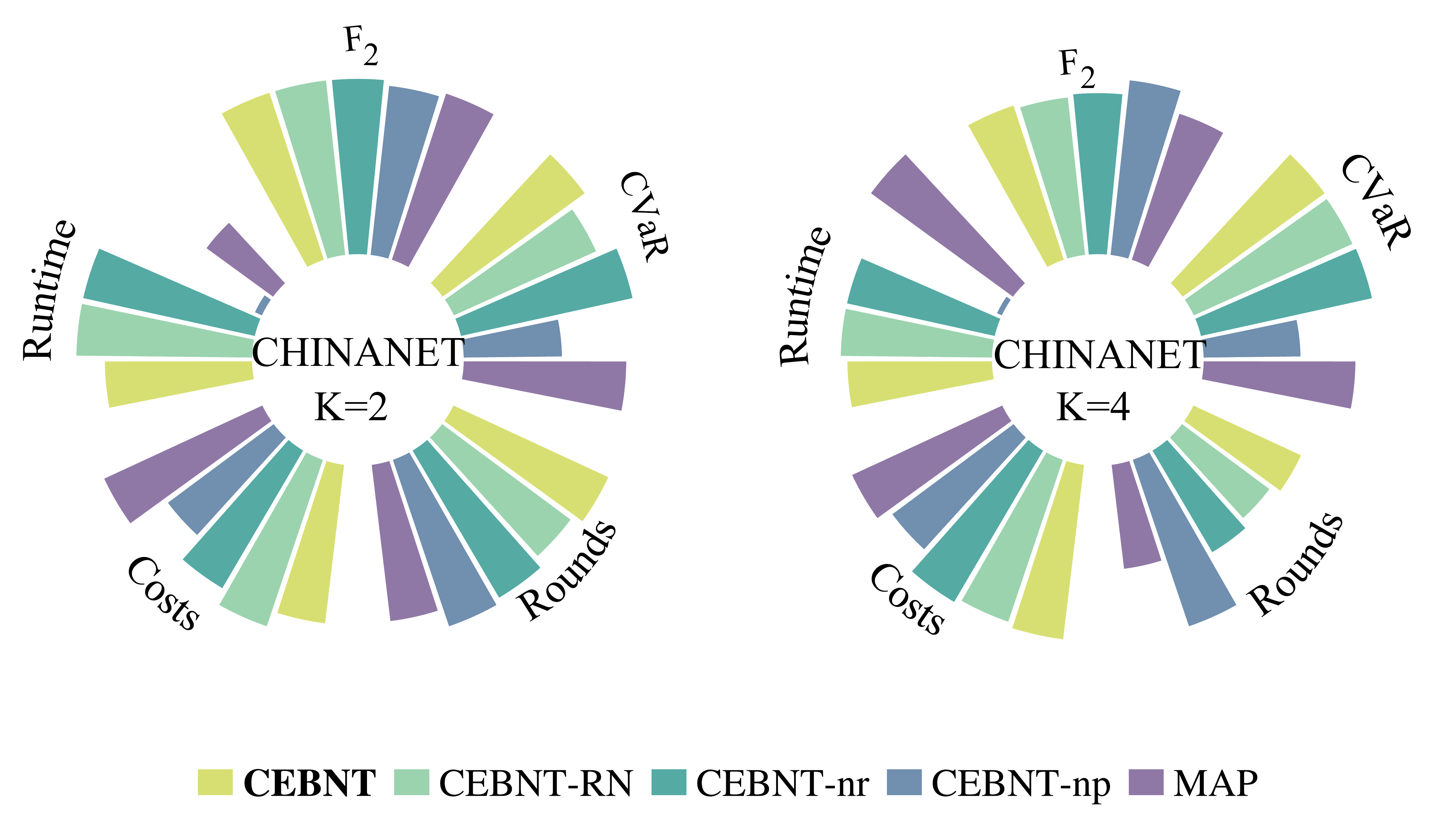}
  \caption{Normalized ablation results on CHINANET at $k=2$ and $k=4$ ($1{,}000$ instances per cell). Larger values indicate better
performance.}
  \label{fig:ablation_radial}
\end{figure}

We quantify the contribution of each CEBNT component by comparing the full scheme with three ablated variants on CHINANET at $k=2$ and $k=4$ ($1{,}000$ instances per cell): \emph{CEBNT-RN}, the risk-neutral variant ($\beta\!\to\!0$); \emph{CEBNT-nr}, which disables the observation-consistency refinement (Lines~5--14 of \algref{cvar_diagnose}); and \emph{CEBNT-np}, which disables state-space pruning (\secref{sec: CVaR_process}). MAP is also included as a reference baseline. Table~\ref{tab:ablation} reports the original values of the five metrics, while Fig.~\ref{fig:ablation_radial} provides a normalized visual comparison. For each congestion level, the metrics are normalized separately and oriented such that a larger value always indicates better performance. Specifically, the $F_2$-score is normalized by the maximum value across methods, whereas $\mathrm{CVaR}_{0.98}$, troubleshooting rounds, overall cost, and runtime are normalized using the minimum-to-observed-value ratio.

As illustrated in Fig.~\ref{fig:ablation_radial}, the full CEBNT scheme provides the most balanced performance across the five metrics at both congestion levels. The detailed results in Table~\ref{tab:ablation} reveal three effects. First, tail-risk control is beneficial in both regimes. Removing it (CEBNT-RN) increases empirical $\mathrm{CVaR}_{0.98}$ by $13\%$ at $k=2$; at $k=4$, the risk-neutral variant also requires more rounds ($1.64$ versus $1.50$), incurs a higher cost ($1.78$ versus $1.73$), and achieves a lower F$_2$-score ($0.766$ versus $0.785$). Second, state-space pruning reduces both runtime and tail risk. Without pruning (CEBNT-np), runtime increases by $48\times$ at $k=2$ and $220\times$ at $k=4$ ($4{,}835$\,ms versus $22$\,ms per instance), while empirical $\mathrm{CVaR}_{0.98}$ increases by $83\%$ and $85\%$, respectively. At $k=4$, the unpruned variant achieves a higher F$_2$-score ($0.852$), but only with substantially greater tail risk, cost, and runtime, consistent with the complexity analysis in \secref{sec: CVaR_process}. Third, the observation-consistency refinement acts as a low-cost
safeguard and provides a small but measurable benefit at the higher
congestion level. Disabling it (CEBNT-nr) leaves all metrics nearly unchanged at $k=2$ but reduces the F$_2$-score from $0.785$ to $0.779$ at $k=4$. Overall, each component contributes measurably to at least one metric.

\begin{table}[!t]
\centering
\scriptsize
\setlength{\tabcolsep}{3.2pt}
\renewcommand{\arraystretch}{0.95}
\caption{Ablation study on CHINANET (1{,}000 instances per cell;
$t$ denotes the average runtime per instance).}
\label{tab:ablation}

\medskip
{\centering\textit{(a) $k=2$}\par}
\vspace{2pt}

\begin{tabular}{@{}lrrrrr@{}}
\toprule
Variant
& $F_2$
& $\mathrm{CVaR}_{0.98}$
& Rounds
& Cost
& $t$ (ms) \\
\midrule
CEBNT     & 0.945 & 3.00 & 1.03 & 1.28 & 6   \\
CEBNT-RN  & 0.944 & 3.39 & 1.10 & 1.16 & 5   \\
CEBNT-nr  & 0.943 & 3.00 & 1.03 & 1.28 & 5   \\
CEBNT-np  & 0.914 & 5.48 & 1.00 & 1.56 & 285 \\
MAP       & 0.940 & 3.25 & 1.12 & 1.17 & 11  \\
\bottomrule
\end{tabular}

\vspace{7pt}

{\centering\textit{(b) $k=4$}\par}
\vspace{2pt}

\begin{tabular}{@{}lrrrrr@{}}
\toprule
Variant
& $F_2$
& $\mathrm{CVaR}_{0.98}$
& Rounds
& Cost
& $t$ (ms) \\
\midrule
CEBNT     & 0.785 & 7.01  & 1.50 & 1.73 & 22   \\
CEBNT-RN  & 0.766 & 7.08  & 1.64 & 1.78 & 21   \\
CEBNT-nr  & 0.779 & 7.03  & 1.51 & 1.73 & 21   \\
CEBNT-np  & 0.852 & 13.00 & 1.00 & 2.02 & 4835 \\
MAP       & 0.742 & 8.15  & 1.71 & 1.84 & 18   \\
\bottomrule
\end{tabular}
\end{table}

\begin{figure}[t]
  \centering
  \includegraphics[width=\columnwidth]{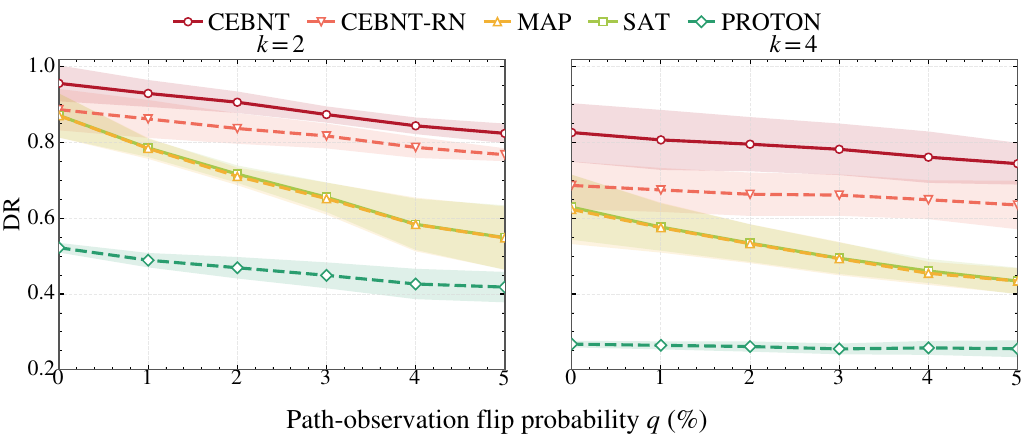}
  \caption{\correct{Detection rate versus the path-observation flip probability $q\in\{0\%,1\%,2\%,3\%,4\%,5\%\}$ at $k=2$ (left) and $k=4$ (right), averaged with equal weight across the four topologies ($1{,}000$ instances per cell); shaded bands indicate the standard deviation across topologies. Union (omitted) maintains a trivial detection rate of $\approx\!1$ with a FPR of $0.58$--$0.93$.}{AE-4}}
  \label{fig: noise}
\end{figure}

\correctoff
\correct{\subsubsection{Robustness to Observation Noise}
\label{section:noise}
The preceding experiments assume perfect path observations. To assess robustness, we repeat the closed-loop evaluation on all four topologies at $k=2$ and $k=4$ using \emph{noisy} observations. Each path state is independently flipped with probability $q\in\{1\%,2\%,3\%,4\%,5\%\}$ ($1{,}000$ instances per cell). \figref{fig: noise} shows the detection rate versus $q$, averaged with equal weight across the four topologies. The exact-consistency benchmarks degrade sharply: at $q=5\%$, MAP and SAT retain only $64\%$--$71\%$ of their noise-free detection rates because a single flipped path can invalidate every sparse consistent diagnosis. CEBNT degrades more gradually, retaining $87\%$ ($k=2$) and $91\%$ ($k=4$) of its noise-free detection rate. Its CVaR objective accounts for ambiguous observations, so conservative decisions under uncertainty also improve robustness to noise. CEBNT remains the least costly nontrivial strategy under noise, with overall costs of $2.16$ at $k=2$ and $2.29$ at $k=4$, compared with $3.29$ and $3.10$ for MAP. Union is trivially immune (its detection rate remains at $\approx\!1$) but is still the most expensive strategy. The smaller number of rounds reported for PROTON under noise reflects earlier termination rather than successful recovery, as it has the lowest detection rate among all algorithms.}{AE-4}

\section{Conclusion}
\correct{This paper combines network tomography with financial risk quantification to develop a risk-controlled diagnostic algorithm that balances maintenance cost and operational risk throughout troubleshooting. The evaluations show that the proposed algorithm controls network operational risk more effectively than existing schemes, particularly under adverse conditions in which competing algorithms degrade.}{R1-12} \correct{Under these conditions, the proposed algorithm reduces empirical $\mathrm{CVaR}_{0.98}$ of the troubleshooting loss by up to $33\%$ relative to the strongest exact-diagnosis benchmark and achieves a detection rate more than $21\%$ higher than those of MAP and SAT in mid-to-high congestion regimes. It also resolves all congested links using only one-third of the overall cost of the progressive monitoring-and-repair scheme PROTON~\cite{arrigoni2024recovering}, while that scheme requires $2.51\times$ as many rounds. Relative to MAP, the proposed scheme reduces overall cost by $7\%$ while explicitly controlling empirical tail risk.}{R1-8}

\correct{Future work will improve the robustness and adaptability of the proposed scheme by refining modified CVaR measures such as RM-CVaR for more precise risk management \cite{Nakagawa_Noma_Abe_2020}, developing large-scale network measurement schemes for broader and more detailed data collection \cite{onlineDesign-NT}, adapting the parameters $\alpha$ and $\beta$ online to time-varying network conditions, and extending the robustness study in \secref{sec:performance-evaluations} to richer noise models and partially available path observations.}{R1-9}

\ifCLASSOPTIONcompsoc
  \section*{Acknowledgments}
\else
  \section*{Acknowledgment}
\fi

This work was supported by the National Natural Science Foundation of China (Grant No. 62271066).

\ifCLASSOPTIONcaptionsoff
  \newpage
\fi

\def\url#1{}  
\iffinal
    \bibliographystyle{IEEEtran}  
\else
    \bibliographystyle{IEEEtran-RevisionAided.bst}  
\fi
\bibliography{network_tomography}

\begin{thebibliography}{10}
\providecommand{\url}[1]{#1}
\csname url@samestyle\endcsname
\providecommand{\newblock}{\relax}
\providecommand{\bibinfo}[2]{#2}
\providecommand{\BIBentrySTDinterwordspacing}{\spaceskip=0pt\relax}
\providecommand{\BIBentryALTinterwordstretchfactor}{4}
\providecommand{\BIBentryALTinterwordspacing}{\spaceskip=\fontdimen2\font plus
\BIBentryALTinterwordstretchfactor\fontdimen3\font minus
  \fontdimen4\font\relax}
\providecommand{\BIBforeignlanguage}[2]{{%
\expandafter\ifx\csname l@#1\endcsname\relax
\typeout{** WARNING: IEEEtran.bst: No hyphenation pattern has been}%
\typeout{** loaded for the language `#1'. Using the pattern for}%
\typeout{** the default language instead.}%
\else
\language=\csname l@#1\endcsname
\fi
#2}}
\providecommand{\BIBdecl}{\relax}
\BIBdecl

\bibitem{Wei2011Model-BasedLinks}
W.~Wei, B.~Wang, D.~Towsley, and J.~Kurose, ``{Model-Based Identification of
  Dominant Congested Links},'' \emph{IEEE/ACM Trans. Netw.}, vol.~19, no.~2,
  pp. 456--469, 4 2011.

\bibitem{Tan2019NetBouncer:Networks}
C.~Tan, Z.~Jin, C.~Guo, T.~Zhang, H.~Wu, K.~Deng, D.~Bi, and D.~Xiang,
  ``{NetBouncer: Active Device and Link Failure Localization in Data Center
  Networks},'' in \emph{The 2019 USENIX Symposium on Networked Systems Design
  and Implementation (NSDI'19)}.\hskip 1em plus 0.5em minus 0.4em\relax Boston,
  MA: USENIX Association, 2 2019, pp. 599--614.

\bibitem{Alabady2021Coding}
S.~Alabady, ``Network monitoring and performance analysis using network coding
  and network tomography,'' \emph{Telecommunications and Radio Engineering},
  vol.~80, no.~1, 2021.

\bibitem{zhao2022seed}
J.~Zhao, Z.~Tan, Y.~Xu, Z.~Zhang, and S.~Lu, ``Seed: a sim-based solution to 5g
  failures,'' in \emph{Proceedings of the ACM SIGCOMM 2022 Conference}, 2022,
  pp. 129--142.

\bibitem{arrigoni2024recovering}
V.~Arrigoni, M.~Prata, and N.~Bartolini, ``Recovering critical service after
  large-scale failures with bayesian network tomography,'' \emph{IEEE/ACM
  Transactions on Networking}, 2024.

\bibitem{He2021NetworkInference}
T.~He, L.~Ma, A.~Swami, and D.~Towsley, \emph{{Network tomography:
  identifiability, measurement design, and network state inference}}.\hskip 1em
  plus 0.5em minus 0.4em\relax Cambridge University Press, 2021.

\bibitem{Zhao2017WhenTomography}
S.~Zhao, Z.~Lu, and C.~Wang, ``{When Seeing Isn't Believing: On Feasibility and
  Detectability of Scapegoating in Network Tomography},'' in \emph{The 2017
  IEEE International Conference on Distributed Computing Systems
  (ICDCS'17)}.\hskip 1em plus 0.5em minus 0.4em\relax Atlanta, GA, USA: IEEE, 6
  2017, pp. 172--182.

\bibitem{Kakkavas2024GenerativeMeasurements}
G.~Kakkavas, N.~Fryganiotis, V.~Karyotis, and S.~Papavassiliou, ``{Generative
  Deep Learning Techniques for Traffic Matrix Estimation From Link Load
  Measurements},'' \emph{IEEE Open Journal of the Communications Society},
  2024.

\bibitem{Kawahara2022NetworkNetworking}
R.~Kawahara, T.~Yano, R.~Tagyo, and D.~Ikegami, ``{Network Tomography for
  Information-Centric Networking},'' \emph{IEICE Transactions on
  Communications}, vol. 105, no.~3, pp. 259--269, 2022.

\bibitem{iot-monitoring-snmp}
P.~Matou{\v s}ek, O.~Ry{\v s}av{\'y}, and L.~Pol{\v c}{\'a}k, ``Unified snmp
  interface for iot monitoring,'' in \emph{2021 IFIP/IEEE International
  Symposium on Integrated Network Management (IM)}, 2021, pp. 938--943.

\bibitem{net-monitoring-P4}
D.~Ding, M.~Savi, F.~Pederzolli, and D.~Siracusa, ``Design and development of
  network monitoring strategies in p4-enabled programmable switches,'' in
  \emph{NOMS 2022-2022 IEEE/IFIP Network Operations and Management Symposium},
  2022, pp. 1--6.

\bibitem{Qin2014ACoding}
P.~Qin, B.~Dai, B.~Huang, G.~Xu, and K.~Wu, ``{A survey on network tomography
  with network coding},'' \emph{IEEE Communications Surveys {\&} Tutorials},
  vol.~16, no.~4, pp. 1981--1995, 2014.

\bibitem{lee2023delayCoding}
Y.~Lee, T.~Ha, A.~Khreishah, W.~Noh, and S.~Cho, ``Delay-controlled
  bidirectional traffic setup scheme to enhance the network coding opportunity
  in real-time industrial iot networks,'' \emph{IEEE Internet of Things
  Journal}, vol.~10, no.~12, pp. 10\,559--10\,574, 2023.

\bibitem{Lawrence2006NetworkDevelopments}
E.~Lawrence, G.~Michailidis, V.~N. Nair, and B.~Xi, ``{Network tomography: A
  review and recent developments},'' \emph{Frontiers in statistics}, pp.
  345--366, 2006.

\bibitem{Kakkavas2020ATomography}
G.~Kakkavas, V.~Karyotis, and S.~Papavassiliou, ``{A Distance-based
  Agglomerative Clustering Algorithm for Multicast Network Tomography},'' in
  \emph{ICC 2020 - 2020 IEEE International Conference on Communications (ICC)},
  2020, pp. 1--7.

\bibitem{Kakkavas2021NetworkOpportunities}
G.~Kakkavas, A.~Stamou, V.~Karyotis, and S.~Papavassiliou, ``{Network
  tomography for efficient monitoring in SDN-enabled 5G networks and beyond:
  Challenges and opportunities},'' \emph{IEEE Communications Magazine},
  vol.~59, no.~3, pp. 70--76, 2021.

\bibitem{Gu2010OptimalTomography}
Y.~Gu, G.~Jiang, V.~Singh, and Y.~Zhang, ``{Optimal probing for unicast network
  delay tomography},'' in \emph{Proceedings of the 2010 IEEE INFOCOM}, 2010,
  pp. 1--9.

\bibitem{Krishnamurthy2012RobustProbes}
A.~Krishnamurthy and A.~Singh, ``{Robust multi-source network tomography using
  selective probes},'' in \emph{2012 Proceedings IEEE INFOCOM}, 2012, pp.
  1629--1637.

\bibitem{Jaggard2013TheMeasurement}
A.~D. Jaggard, S.~Kopparty, V.~Ramachandran, and R.~N. Wright, ``{The Design
  Space of Probing Algorithms for Network-Performance Measurement},'' in
  \emph{Proceedings of the ACM SIGMETRICS/International Conference on
  Measurement and Modeling of Computer Systems}, ser. SIGMETRICS '13.\hskip 1em
  plus 0.5em minus 0.4em\relax New York, NY, USA: Association for Computing
  Machinery, 2013, pp. 105--116.

\bibitem{He2015FisherTomography}
T.~He, C.~Liu, A.~Swami, D.~Towsley, T.~Salonidis, A.~I. Bejan, and P.~Yu,
  ``{Fisher Information-based Experiment Design for Network Tomography},'' in
  \emph{Proceedings of the 2015 ACM SIGMETRICS International Conference on
  Measurement and Modeling of Computer Systems}.\hskip 1em plus 0.5em minus
  0.4em\relax New York, NY, USA: ACM, 6 2015, pp. 389--402.

\bibitem{Ogino2016DecentralizedPartitioning}
N.~Ogino, T.~Kitahara, S.~Arakawa, G.~Hasegawa, and M.~Murata, ``{Decentralized
  boolean network tomography based on network partitioning},'' in \emph{NOMS
  2016 - 2016 IEEE/IFIP Network Operations and Management Symposium}, 2016, pp.
  162--170.

\bibitem{Dong2017OptimalNetworks}
W.~Dong, Y.~Gao, W.~Wu, J.~Bu, C.~Chen, and X.~Li, ``{Optimal Monitor
  Assignment for Preferential Link Tomography in Communication Networks},''
  \emph{IEEE/ACM Transactions on Networking}, vol.~25, no.~1, pp. 210--223, 2
  2017.

\bibitem{Ogino2018LightweightNetworks}
N.~Ogino, T.~Kitahara, S.~Arakawa, G.~Hasegawa, and M.~Murata, ``{Lightweight
  boolean network tomography based on partition of managed networks},''
  \emph{Journal of Network and Systems Management}, vol.~26, no.~2, pp.
  284--313, 2018.

\bibitem{Feng2021BoundTomography}
C.~Feng, J.~An, K.~Wu, and J.~Wang, ``{Bound inference and reinforcement
  learning-based path construction in bandwidth tomography},'' \emph{IEEE/ACM
  Transactions on Networking}, 2021.

\bibitem{Arrigoni2021TopologyIdentification}
V.~Arrigoni, N.~Bartolini, and A.~Massini, ``{Topology Agnostic Bounds on
  Minimum Requirements for Network Failure Identification},'' \emph{IEEE
  Access}, vol.~9, pp. 6076--6086, 2021.

\bibitem{TAGYO2021NetworkRouting}
R.~TAGYO, D.~IKEGAMI, and R.~KAWAHARA, ``{Network Tomography using Routing
  Probability for Undeterministic Routing},'' \emph{IEICE Transactions on
  Communications}, p. 2020EBP3149, 2021.

\bibitem{Kakkavas2022TopologyMeasurements}
G.~Kakkavas, V.~Karyotis, and S.~Papavassiliou, ``{Topology Inference and Link
  Parameter Estimation Based on End-to-End Measurements},'' \emph{Future
  Internet}, vol.~14, no.~2, p.~45, 1 2022.

\bibitem{li2022simultaneousTopology}
Y.~Li and K.~Deng, ``Simultaneous topology and loss tomography via a modified
  theme dictionary model,'' \emph{IEEE Transactions on Signal Processing},
  vol.~70, pp. 4239--4251, 2022.

\bibitem{Rad2016DelayChain}
N.~E. Rad, Y.~Ephraim, and B.~L. Mark, ``{Delay network tomography using a
  partially observable bivariate Markov chain},'' \emph{IEEE/ACM Transactions
  on Networking}, vol.~25, no.~1, pp. 126--138, 2016.

\bibitem{Sartzetakis2023NetworkRouting}
I.~Sartzetakis and E.~Varvarigos, ``{Network Tomography with Partial Topology
  Knowledge and Dynamic Routing},'' \emph{Journal of Network and Systems
  Management}, vol.~31, no.~4, 10 2023.

\bibitem{Tao2024Delay-AwareLearning}
X.~Tao, D.~Monaco, A.~Sacco, S.~Silvestri, and G.~Marchetto, ``{Delay-Aware
  Routing in Software-Defined Networks Via Network Tomography and Reinforcement
  Learning},'' \emph{IEEE Transactions on Network Science and Engineering},
  2024.

\bibitem{Qiao2020RobustDiagnosis}
Y.~Qiao, J.~Jiao, X.~Cui, and Y.~Rao, ``{Robust Loss Inference in the Presence
  of Noisy Measurements and Hidden Fault Diagnosis},'' \emph{IEEE/ACM
  Transactions on Networking}, vol.~28, no.~1, pp. 43--56, 2 2020.

\bibitem{Shinzaki2023DemonstrationIdentification}
R.~Shinzaki, M.~Eto, K.~Tajima, K.~Sone, S.~Yoshida, S.~Oda, I.~Kim,
  O.~Vassilieva, P.~Palacharla, and T.~Hoshida, ``{Demonstration of Optical
  Network Tomography with Software Prototype--Anomaly Loss Monitoring and
  Fiber-Type Identification},'' \emph{IEICE Technical Report; IEICE Tech.
  Rep.}, vol. 123, no.~69, pp. 57--62, 2023.

\bibitem{jin2022Bandwidth}
T.~Jin, W.~Li, Q.~Li, Q.~Huang, Y.~Jiang, and S.~Xia, ``Fabmon: Enabling fast
  and accurate network available bandwidth estimation,'' in \emph{2022 IEEE/ACM
  30th International Symposium on Quality of Service (IWQoS)}.\hskip 1em plus
  0.5em minus 0.4em\relax IEEE, 2022, pp. 1--11.

\bibitem{Zarifzadeh2012RangeTomography}
S.~Zarifzadeh, M.~Gowdagere, and C.~Dovrolis, ``{Range Tomography: Combining
  the Practicality of Boolean Tomography with the Resolution of Analog
  Tomography},'' in \emph{The 2012 ACM Internet Measurement Conference
  (IMC'12)}, ser. IMC '12.\hskip 1em plus 0.5em minus 0.4em\relax New York, NY,
  USA: Association for Computing Machinery (ACM), 11 2012, pp. 385--398.

\bibitem{Cho_Nithyanand_Razaghpanah_Gill_2017}
S.~Cho, R.~Nithyanand, A.~Razaghpanah, and P.~Gill, ``A churn for the better:
  Localizing censorship using network-level path churn and network
  tomography,'' \emph{arXiv: Cryptography and Security,arXiv: Cryptography and
  Security}, Jun 2017.

\bibitem{Wang2017CompressedMeasurements}
W.~Wang, X.~Gan, W.~Bai, X.~Wang, and X.~Tian, ``{Compressed sensing based
  network tomography using end-to-end path measurements},'' in \emph{The 2017
  IEEE International Conference on Communications (ICC'17)}.\hskip 1em plus
  0.5em minus 0.4em\relax Paris, France: IEEE, 5 2017, pp. 1--6.

\bibitem{Bartolini2020OnTomography}
N.~Bartolini, T.~He, V.~Arrigoni, A.~Massini, F.~Trombetti, and H.~Khamfroush,
  ``{On fundamental bounds on failure identifiability by boolean network
  tomography},'' \emph{IEEE/ACM Transactions on Networking}, vol.~28, no.~2,
  pp. 588--601, 2020.

\bibitem{Paranjothi2020VANETomo:Tomography}
A.~Paranjothi, M.~S. Khan, R.~Patan, R.~M. Parizi, and M.~Atiquzzaman,
  ``{VANETomo: A congestion identification and control scheme in connected
  vehicles using network tomography},'' \emph{Computer Communications}, vol.
  151, pp. 275--289, 2020.

\bibitem{Duffield2022Wavelet}
Y.~Feng and N.~Duffield, ``Multiscale energy network tomography,'' in
  \emph{2022 IFIP Networking Conference (IFIP Networking)}, 2022, pp. 1--9.

\bibitem{Tati2014RobustFailures}
S.~Tati, S.~Silvestri, T.~He, and T.~L. Porta, ``{Robust Network Tomography in
  the Presence of Failures},'' in \emph{The 2014 IEEE International Conference
  on Distributed Computing Systems (ICDCS'14)}.\hskip 1em plus 0.5em minus
  0.4em\relax Madrid, Spain: IEEE, 6 2014, pp. 481--492.

\bibitem{Ren2016RobustAssignment}
W.~Ren and W.~Dong, ``{Robust network tomography: K-identifiability and monitor
  assignment},'' in \emph{Proceedings of the 2016 IEEE INFOCOM}, 2016, pp.
  1--9.

\bibitem{Ma2017NetworkMeasurements}
L.~Ma, T.~He, A.~Swami, D.~Towsley, and K.~K. Leung, ``{Network Capability in
  Localizing Node Failures via End-to-End Path Measurements},'' \emph{IEEE/ACM
  Transactions on Networking}, vol.~25, no.~1, pp. 434--450, 2 2017.

\bibitem{Li2020Bound-basedMetrics}
H.~Li, Y.~Gao, W.~Dong, and C.~Chen, ``{Bound-based Network Tomography for
  Inferring Interesting Link Metrics},'' in \emph{The 2020 IEEE Conference on
  Computer Communications (INFOCOM'20)}.\hskip 1em plus 0.5em minus 0.4em\relax
  Toronto, ON, Canada: IEEE, 7 2020, pp. 1588--1597.

\bibitem{Ikeuchi2024NetworkRouting}
H.~Ikeuchi and H.~Saito, ``Network tomography based on adaptive measurements in
  probabilistic environments,'' \emph{IEEE Transactions on Information Theory},
  vol.~70, no.~11, pp. 8251--8265, 2024.

\bibitem{Arrigoni2023ALocalization}
V.~Arrigoni, N.~Bartolini, A.~Massini, and F.~Trombetti, ``{A Bayesian Approach
  to Network Monitoring for Progressive Failure Localization},'' \emph{IEEE/ACM
  Transactions on Networking}, vol.~31, no.~2, pp. 770--783, 4 2023.

\bibitem{Nguyen_Thiran_2007}
H.~X. Nguyen and P.~Thiran, ``The boolean solution to the congested ip link
  location problem: Theory and practice,'' in \emph{IEEE INFOCOM 2007 - 26th
  IEEE International Conference on Computer Communications}, Jan 2007.

\bibitem{He2018DistributedTomography}
T.~He, ``{Distributed Link Anomaly Detection via Partial Network Tomography},''
  \emph{SIGMETRICS Perform. Eval. Rev.}, vol.~45, no.~3, pp. 29--42, 3 2018.

\bibitem{Xu2023LSA:Tomography}
X.~Xu, Y.~Wang, L.~Xu, and D.~Li, ``{LSA: Understanding the Threat of
  Link-based Scapegoating Attack in Network Tomography},'' \emph{IEEE
  Transactions on Network Science and Engineering}, 2023.

\bibitem{Dhamdhere2007NetDiagnoser:Data}
A.~Dhamdhere, R.~Teixeira, C.~Dovrolis, and C.~Diot, ``{NetDiagnoser:
  Troubleshooting network unreachabilities using end-to-end probes and routing
  data},'' in \emph{Proceedings of the 2007 ACM CoNEXT conference}, 2007, pp.
  1--12.

\bibitem{Ghita2013TowardTomography}
D.~Ghita, K.~Argyraki, and P.~Thiran, ``{Toward Accurate and Practical Network
  Tomography},'' \emph{SIGOPS Oper. Syst. Rev.}, vol.~47, no.~1, pp. 22--26, 1
  2013.

\bibitem{Raman2022NetworkDevices}
R.~S. Raman, M.~Wang, J.~Dalek, J.~Mayer, and R.~Ensafi, ``{Network Measurement
  Methods for Locating and Examining Censorship Devices},'' in
  \emph{Proceedings of the 18th International Conference on Emerging Networking
  EXperiments and Technologies}, ser. CoNEXT '22.\hskip 1em plus 0.5em minus
  0.4em\relax New York, NY, USA: Association for Computing Machinery, 2022, pp.
  18--34.

\bibitem{Ibraheem2023NetworkNetwork}
A.~Ibraheem, Z.~Sheng, G.~Parisis, and D.~Tian, ``{Network Tomography-based
  Anomaly Detection and Localisation in Centralised In-Vehicle Network},'' in
  \emph{2023 IEEE International Conference on Omni-layer Intelligent Systems
  (COINS)}, 2023, pp. 1--6.

\bibitem{Zhao2019MeasurementDefense}
S.~Zhao, Z.~Lu, and C.~Wang, ``{Measurement integrity attacks against network
  tomography: Feasibility and defense},'' \emph{IEEE Transactions on Dependable
  and Secure Computing}, vol.~18, no.~6, pp. 2617--2630, 2019.

\bibitem{Hou2021CombatingObfuscation}
T.~Hou, T.~Wang, Z.~Lu, and Y.~Liu, ``{Combating Adversarial Network Topology
  Inference by Proactive Topology Obfuscation},'' \emph{IEEE/ACM Transactions
  on Networking}, vol.~29, no.~6, pp. 2779--2792, 2021.

\bibitem{Chiu2021StealthyMeasurements}
C.-C. Chiu and T.~He, ``{Stealthy DGoS Attack Against Network Tomography: The
  Role of Active Measurements},'' \emph{IEEE Transactions on Network Science
  and Engineering}, vol.~8, no.~2, pp. 1745--1758, 2021.

\bibitem{Kim2008ACongestion}
M.~S. Kim, T.~Kim, Y.-J. Shin, S.~S. Lam, and E.~J. Powers, ``{A wavelet-based
  approach to detect shared congestion},'' \emph{IEEE/ACM Transactions on
  Networking}, vol.~16, no.~4, pp. 763--776, 2008.

\bibitem{Du2025IdentificationLearning}
C.~Du, Z.~Yu, and X.~Wang, ``Identification of path congestion status for
  network performance tomography using deep spatial-temporal learning,''
  \emph{Computer Communications}, vol. 239, p. 108194, 2025.

\bibitem{Hu2026NetworkNetwork}
Y.~Hu, J.~Wang, and L.~Zhao, ``Network tomography with path-centric graph
  neural network,'' in \emph{Proceedings of the Nineteenth ACM International
  Conference on Web Search and Data Mining (WSDM '26)}.\hskip 1em plus 0.5em
  minus 0.4em\relax ACM, 2026, pp. 184--194.

\bibitem{Fan2026SequentialMonitoring}
X.~Fan and L.~Huang, ``Sequential network tomography: Exploiting the temporal
  correlation in network monitoring,'' \emph{Journal of Network and Systems
  Management}, vol.~34, no.~3, p.~87, 2026.

\bibitem{Saadi2019DelayCongestion-survey}
R.~Al-Saadi, G.~Armitage, J.~But, and P.~Branch, ``A survey of delay-based and
  hybrid tcp congestion control algorithms,'' \emph{IEEE Communications Surveys
  \& Tutorials}, vol.~21, no.~4, pp. 3609--3638, 2019.

\bibitem{Sarykalin_Serraino_Uryasev_2008}
S.~Sarykalin, G.~Serraino, and S.~Uryasev, \emph{Value-at-Risk vs. Conditional
  Value-at-Risk in Risk Management and Optimization}.\hskip 1em plus 0.5em
  minus 0.4em\relax Informs, Sep 2008, pp. 270--294.

\bibitem{Nakagawa_Noma_Abe_2020}
K.~Nakagawa, S.~Noma, and M.~Abe, ``Rm-cvar: Regularized multiple $\beta$-cvar
  portfolio,'' in \emph{Proceedings of the Twenty-Ninth International Joint
  Conference on Artificial Intelligence}, Jul 2020.

\bibitem{Nakagawa_Ito_2021}
K.~Nakagawa and K.~Ito, ``Taming tail risk: Regularized multiple $\beta$
  worst-case cvar portfolio,'' \emph{Symmetry}, vol.~13, no.~6, p. 922, May
  2021.

\bibitem{CVaR-ITS}
E.~Papatzikou and A.~Stathopoulos, ``Conditional value-at-risk optimization of
  traffic control at isolated intersection,'' in \emph{2017 5th IEEE
  International Conference on Models and Technologies for Intelligent
  Transportation Systems (MT-ITS)}, 2017, pp. 627--632.

\bibitem{rockafellar2000optimization}
R.~T. Rockafellar, S.~Uryasev \emph{et~al.}, ``Optimization of conditional
  value-at-risk,'' \emph{Journal of risk}, vol.~2, pp. 21--42, 2000.

\bibitem{ROCKAFELLAR20021443}
R.~Rockafellar and S.~Uryasev, ``Conditional value-at-risk for general loss
  distributions,'' \emph{Journal of Banking \& Finance}, vol.~26, no.~7, pp.
  1443--1471, 2002.

\bibitem{CVaR_industrial_1}
R.~Lotfi, Y.~Z. Mehrjerdi, M.~S. Pishvaee, A.~Sadeghieh, and G.-W. Weber, ``A
  robust optimization model for sustainable and resilient closed-loop supply
  chain network design considering conditional value at risk,'' \emph{Numerical
  Algebra, Control \&amp; Optimization}, p. 221, Jan 2021.

\bibitem{TEAVAR}
J.~Bogle, N.~Bhatia, M.~Ghobadi, I.~Menache, N.~Bj{\o}rner, A.~Valadarsky, and
  M.~Schapira, ``Teavar: striking the right utilization-availability balance in
  wan traffic engineering,'' in \emph{Proceedings of the ACM Special Interest
  Group on Data Communication}, Aug 2019.

\bibitem{CVaR_economic_1}
Y.~Fan, Y.~Feng, and Y.~Shou, ``A risk-averse and buyer-led supply chain under
  option contract: Cvar minimization and channel coordination,''
  \emph{International Journal of Production Economics}, pp. 66--81, Jan 2020.

\bibitem{teneggi2023trust-convex}
J.~Teneggi, M.~Tivnan, W.~Stayman, and J.~Sulam, ``How to trust your diffusion
  model: A convex optimization approach to conformal risk control,'' in
  \emph{International Conference on Machine Learning}.\hskip 1em plus 0.5em
  minus 0.4em\relax PMLR, 2023, pp. 33\,940--33\,960.

\bibitem{Topology-Zoo}
S.~Knight, H.~X. Nguyen, N.~Falkner, R.~Bowden, and M.~Roughan, ``The internet
  topology zoo,'' \emph{IEEE Journal on Selected Areas in Communications},
  vol.~29, no.~9, pp. 1765--1775, 2011.

\bibitem{onlineDesign-NT}
X.~Wang, Y.-Z.~J. Chen, M.~G. de~Andrade, M.~Hajiesmaili, J.~Lui, T.~He, and
  D.~Towsley, ``Online experimental design for network tomography,''
  \emph{arXiv preprint arXiv:2504.21549}, 2025.

\end{thebibliography}

\vfill

\end{document}